\documentclass[lettersize, journal]{IEEEtran}

\usepackage{enumitem}
\usepackage{xcolor}
\usepackage{amsmath,amssymb}
\usepackage{booktabs}
\usepackage{float}
\usepackage{graphicx}
\graphicspath{{figs/}}
\usepackage{hyperref}
\usepackage{xcolor}
\usepackage{paralist}
\usepackage[normalem]{ulem}

\newtheorem{assumption}{Assumption}

\title{Semi-Supervised Multimodal Medical Classification Using Ensembles of Verifiers}

\author{
Yhonatan Kvich$^{1,*}$, Safit Levy$^{1,*}$, Adi Wegerhoff$^{1}$, Ahuva Grubstein$^{2,3}$, Eli Atar$^{2,3}$, Yonina C. Eldar$^{1}$\\
$^{1}$Faculty of Mathematics and Computer Science, Weizmann Institute of Science, Israel\\
$^{2}$Radiology Department, Beilinson Campus, Rabin Medical Center, Israel\\
$^{3}$Gray Faculty of Medicine and Health Sciences, Tel Aviv University, Israel\\
$^{*}$Equal contribution\\
\thanks{This research was supported in part by the Israel Precision Medicine Partnership (IPMP), the Israel Science Foundation (ISF) under Grant No.~3805/21, the European Research Council (ERC) under the European Union's Horizon 2020 research and innovation program under Grant No.~101000967, and the Swiss Society Institute for Cancer Prevention Research at the Weizmann Institute of Science, Rehovot, Israel.
}
}

\begin{document}

\maketitle

\begin{abstract}
Multimodal (MM) learning can improve medical classification by combining complementary information from different data sources, but its performance is often limited by the availability of reliable labels. We propose a semi-supervised MM classification framework based on ensembles of verifiers. A small labeled subset is used to train simple linear classification heads on fixed pretrained feature extractors from different modalities and backbone architectures, producing multiple modality-specific verifiers. Their outputs are then combined using semi-supervised and unsupervised ensemble methods, including variants of FUSE that estimate verifier reliability from prediction statistics without requiring ground-truth labels during ensembling. We evaluate the framework on MM breast cancer (BC) imaging data comprising ultrasound (US) and mammography (MG). Two binary tasks are considered: normal versus abnormal, where abnormal includes benign and malignant findings, and malignant versus nonmalignant, where the latter combines normal and benign cases. The proposed framework achieves performance close to fully supervised references while using substantially fewer labeled samples. FUSE-based methods dominate the best-performing configurations for both classification tasks, with diversity-promoting variants providing particular benefits for malignancy detection. We further show that explicitly promoting target conditional independence is particularly beneficial for the more challenging malignancy task. Analysis of the resulting ensemble weights provides interpretability by revealing the relative contribution of individual verifiers and modalities.
\end{abstract}


\section{Introduction}

Medical and healthcare data are increasingly heterogeneous, spanning electronic health records, medical images, laboratory measurements, genomic information, clinical notes, and continuously acquired physiological signals. Artificial intelligence~(AI), including machine learning~(ML) and deep learning~(DL), can identify complex relationships within such data and construct predictive models for a wide range of clinical tasks. Consequently, AI-based methods have received growing attention in medicine, particularly for diagnostic and prognostic applications~\cite{abramoff2018pivotal,rajpurkar2022ai}. Nevertheless, many existing approaches rely on a single data source or modality~\cite{kline2022multimodal}, limiting their ability to incorporate the full range of information available during clinical assessment.

Clinical decision-making, in contrast, typically involves integrating evidence from multiple sources, such as imaging findings, laboratory and structured clinical data, patient history, and free-text reports~\cite{huang2020fusion}. This broader context may be essential for reliable diagnosis and prognosis, and several studies have shown that omitting relevant information can reduce predictive performance and clinical utility~\cite{leslie2000influence, castillo2021effect}. The importance of complementary information is especially evident in medical imaging. For example, more than 70\% of radiologists reported frequently requiring additional clinical information beyond what was provided, while nearly 90\% indicated that such information was important and could influence their interpretation~\cite{boonn2009radiologist}. Similar observations have been reported in ophthalmology~\cite{wang2018value}, pathology~\cite{ombrello2014genetics}, and dermatology~\cite{bergenmar2002detection}, where image interpretation often depends on information that is not directly visible in the image itself.

Multimodal~(MM) learning aims to combine multiple data types or sources within a unified predictive framework, thereby providing a more comprehensive representation of the patient and more closely reflecting clinical reasoning. Although the field is still developing, MM models have already been explored in cardiology~\cite{li2021prediction,sato2025enhancing}, dermatology~\cite{liu2020deep}, oncology~\cite{yala2019deep, kyono2020improving}, and radiology~\cite{wu2021radiological}. However, their broader adoption remains limited by challenges associated with data alignment, missing modalities, model design, interpretability, and deployment. Developing methods that reduce these barriers could therefore extend the benefits of MM learning across a wide range of medical applications.
General-purpose frameworks based on automated machine learning~(AutoML) and ensemble learning can automate model selection and hyperparameter optimization, thereby facilitating the development of robust clinical predictors. AutoPrognosis~\cite{imrie2023autoprognosis}, for example, has been applied to cardiovascular disease~\cite{alaa2019cardiovascular,imrie2025redefining}, cystic fibrosis~\cite{alaa2018prognostication}, breast cancer~(BC)~\cite{alaa2021machine}, and lung cancer~\cite{callender2023assessing}. However, similar to Auto-sklearn~\cite{feurer2015efficient}, Auto-Weka~\cite{thornton2013auto}, and TPOT~\cite{olson2016tpot}, the original framework was primarily designed for tabular data. AutoPrognosis-M~\cite{imrie2025automated} extends this approach to MM settings by integrating tabular and medical imaging data.

BC is a major cause of cancer-related mortality among women, making accurate and early detection essential. Mammography~(MG) remains the primary screening modality because of its ability to reveal small lesions and early signs of disease~\cite{fenichel2016american}. However, its sensitivity may be reduced in dense breasts, where overlapping fibroglandular tissue can obscure abnormalities. Ultrasound~(US) is therefore commonly used as a complementary modality, particularly for women with dense breast tissue or elevated risk. Digital breast tomosynthesis~(DBT) further reduces the effect of tissue overlap by providing a three-dimensional representation of the breast, while synthesized C-view images provide a two-dimensional MG representation without requiring an additional conventional MG acquisition~\cite{houssami2013overview}. Although these modalities provide complementary diagnostic information, their combined interpretation increases the workload of radiologists, which is particularly challenging given the global shortage of imaging specialists~\cite{gulland2016staff}. Moreover, the interpretation of multiple modalities may introduce substantial inter-reader variability~\cite{lazarus2006bi,trieu2023impact}, motivating the development of automated methods that can integrate information across breast-imaging modalities.

DL has shown considerable potential for BC classification using either MG~\cite{lauritzen2024early, raya2021ai,dembrower2020comparison} or US~\cite{shen2019globally,ellis2024classification}. To overcome the individual limitations of these modalities, several studies have combined MG and US and demonstrated improved performance compared with unimodal models~\cite{ha2024screening,atrey2023mammography,habib2020automatic,cong2017selective}. However, most existing MM approaches focus on distinguishing benign from malignant lesions~\cite{atrey2023mammography,habib2020automatic,cong2017selective,atrey2024integration,chen2025deep}, thereby assuming that a suspicious finding has already been identified. Many also rely on manually annotated or cropped regions of interest~\cite{atrey2023mammography,habib2020automatic,cong2017selective,atrey2024integration}, which increases radiologist involvement and may discard diagnostically relevant information outside the selected lesion region, including findings associated with multifocal disease~\cite{avera2023current}. In our recent work~\cite{kvich2026multi}, we proposed a fully automatic patient-level MM framework that combines US, conventional MG, and synthesized C-view MG to perform three-way classification among normal, benign, and malignant cases. The method operates on the complete images, requires neither manual lesion localization nor intermediate physician input, and improves classification compared with single-modality~(SM) models. Nevertheless, this framework was developed in a fully supervised setting and therefore depends on the availability of sufficiently large, accurately labeled MM datasets.
Medical annotations may require expert interpretation, consensus among radiologists, longitudinal follow-up, or confirmatory examinations such as MRI and biopsy, making reliable labels costly and difficult to obtain~\cite{wang2021annotation}. 

Semi-supervised learning aims to improve prediction by combining a limited labeled set with a larger collection of unlabeled samples~\cite{chapelle2009semi,zhu2009introduction}. Under suitable structural assumptions, such as the cluster assumption, semi-supervision can substantially improve upon supervised learning~\cite{rigollet2007generalization,singh2008unlabeled}, whereas without such assumptions, the benefit of unlabeled data may be limited~\cite{ben2008does}.

In this work, the labeled subset is used to train simple classification heads, on fixed pretrained feature extractors derived from different modalities and model architectures. The resulting classifiers are referred to as \emph{verifiers}, following the terminology used in verification-based inference, where learned models provide imperfect assessments of candidate predictions or responses~\cite{lightman2024let,cobbe2021training,nakano2021webgpt,sun2024fast}. Because practical verifiers are inherently imperfect and may differ substantially in reliability~\cite{zhao2025sample,saad2025shrinking}, their outputs are combined using semi-supervised or unsupervised ensemble methods rather than being treated equally through simple averaging or majority voting~\cite{verga2024replacing,lifshitz2025multi}. 
Of particular interest is fully unsupervised score ensembling~(FUSE)~\cite{lee2026fuse}, an unsupervised ensemble method based on the statistical aggregation frameworks of Parisi et al.~\cite{parisi2014ranking} and Jaffe et al.~\cite{jaffe2015estimating}. It was originally developed for large-language-model~(LLM) response selection, where it matched or outperformed unsupervised and semi-supervised alternatives across benchmarks including GPQA Diamond, Humanity's Last Exam, and IMO Shortlist.

Here, we address a different scientific question: whether verifiers constructed from limited labeled patient data can be sufficiently accurate and diverse for unsupervised ensembling to remain effective in MM classification. Unlike LLM response selection, where a given set of verifiers scores multiple candidate responses, our setting requires the verifiers themselves to be constructed from few labeled samples and then combined to produce a patient-level class probability. We inherit from FUSE its moment-based reliability estimation, threshold optimization, and final predictor, while adapting these components to patient-level classification. Our framework constructs modality- and backbone-specific verifiers using frozen feature extractors and simple trainable heads, and our main methodological addition is to promote diversity already during verifier construction through a regularization term in the training objective. We further adapt the predictor objective to patient-level probability estimation and compare the resulting approach with other ensemble and reference methods. Thus, although the FUSE ensemble stage is fully unsupervised, the overall framework is semi-supervised because labeled data are required to construct the verifiers. To our knowledge, this is the first application of FUSE to MM medical classification.

\begin{figure*}[t]
\centering
\includegraphics[width=\textwidth]{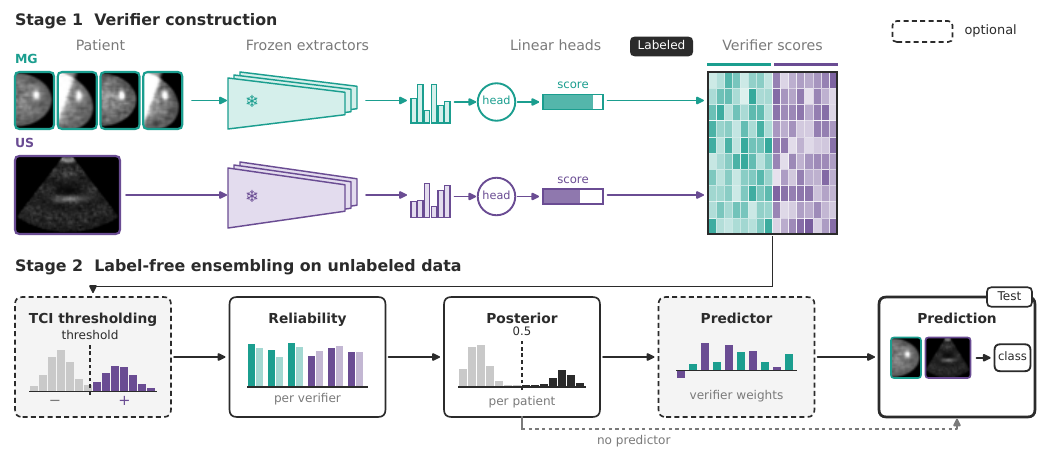}
\caption{Overview of the proposed approach. Modality-specific verifiers are linear
classification heads trained on frozen pretrained feature extractors using the
labeled subset. Their outputs on the unlabeled subset are then combined without
labels by FUSE, which estimates the reliability of each verifier, optionally after
learning score thresholds that encourage TCI,
and optionally fits a final predictor to the resulting posterior. Thumbnails are
schematic illustrations.}
\label{fig:pipeline}
\end{figure*}

We apply this framework to the MM BC dataset introduced in our previous work~\cite{kvich2026multi}, comprising US and MG data. Using cross-validation~(CV), the data are divided in each fold into labeled, unlabeled, and test subsets. The labeled subset is used to train single-layer classification heads on fixed pretrained feature extractors, thereby producing multiple modality-specific verifiers. Their outputs are then combined using semi-supervised and unsupervised ensemble methods (Fig.~\ref{fig:pipeline}). We first consider normal-versus-abnormal classification, where abnormal includes both benign and malignant findings, and find that FUSE-based approaches consistently occupy the top-performing configurations. We then consider malignant-versus-nonmalignant classification, where the nonmalignant class combines normal and benign cases, for which FUSE variants again dominate the best-performing configurations, with diversity promotion providing a stronger benefit. Across both tasks, the proposed approach achieves performance close to fully supervised references despite using substantially fewer labeled samples and considerably simpler verifier and fusion. Beyond classification performance, the resulting ensembles provide interpretability by revealing which verifiers, modalities, and feature representations contribute most strongly to the final decision, with US contributing more strongly to normal-versus-abnormal classification and MG becoming more dominant for malignancy detection.

The remainder of this paper is organized as follows. Section~\ref{sec:verifier_ensemble} presents the semi-supervised verifier construction and ensemble-learning framework, followed by the MM breast imaging setting and experimental protocol in Section~\ref{sec:breast_imaging}. The results and their analysis are provided in Section~\ref{sec:results}, and Section~\ref{sec:gradcam} presents Grad-CAM analysis. Section~\ref{sec:conclusion} concludes the paper.

\section{Semi-Supervised Verifier Construction and Ensemble Learning}
\label{sec:verifier_ensemble}

We consider a semi-supervised setting in which only a small subset of the available samples is labeled. Classical ensemble-learning formulations typically assume that a collection of sufficiently accurate and sufficiently diverse verifiers is already available. Here, these verifiers must first be constructed from the limited labeled data. Each verifier combines a fixed pretrained feature extractor with a trainable classification head; by default, the head is a single linear layer followed by a sigmoid (Section~\ref{subsec:exp_protocol} also considers a multilayer head). Different modalities and pretrained backbone architectures therefore provide multiple verifiers for the same task.

The classification heads are trained on the labeled subset using a standard classification objective $\mathcal{L}_{\mathrm{class}}$ such as cross-entropy~(CE), while the remaining samples are left unlabeled for subsequent use by the ensemble methods. We intentionally use a linear head for each verifier to improve generalization in the limited-label setting, at the cost of lower expressive power than a more complex network that could benefit from substantially more labeled data. We also consider variants that add a regularization term during training to promote statistical diversity among the verifiers using the unlabeled dataset, as described later in this section.

Once trained, the verifiers are treated as black-box predictors by the ensemble methods. The ensemble operates only on their outputs and does not require knowledge of the underlying modality, feature extractor, or training procedure. The remainder of this section therefore formulates the ensemble-learning problem directly in terms of the verifier predictions and describes the semi-supervised and unsupervised methods used to combine them.

\subsection{Verifier Score Formulation}
\label{subsec:verifier_construction}

Consider \(n\) samples with ground-truth labels
\(y_i\in\{-1,1\}\), \(i=1,\ldots,n\), and $m$ deterministic verifiers $v_1,\dots,v_m$, where $v_j=h_j\circ\phi_j$ composes the fixed pretrained feature extractor $\phi_j$ with the trainable classification head $h_j$. For the \(i\)th sample, verifier \(v_j\)
produces a score \(v_{ij}=v_j(\mathbf{x}_i)\in[0,1]\), where larger
values indicate stronger support for the positive class. The verifier
outputs are collected in the score matrix
\begin{equation}
\mathbf{V}
=
\begin{bmatrix}
v_{11} & \cdots & v_{1m}\\
\vdots & \ddots & \vdots\\
v_{n1} & \cdots & v_{nm}
\end{bmatrix}
\in[0,1]^{n\times m}.
\label{eq:verifier_matrix}
\end{equation}
Each row \(\mathbf{V}_{i\bullet}\) contains the scores assigned to one
sample by all verifiers, whereas each column contains the scores of one
verifier across the dataset. In our application, the rows correspond to
patients. In response-selection settings, such as that considered
in~\cite{saad2025shrinking, lee2026fuse}, they instead correspond to independently
generated candidate responses.


Throughout, $\tilde v_{ij}$ denotes the transformed score used by the ensemble: $\tilde v_{ij}=2v_{ij}-1\in[-1,1]$ for the soft variants and $\tilde v_{ij}=g_\tau(v_{ij})\in\{-1,1\}$ after thresholding (Section~\ref{subsec:fuse}); $\tilde V$ is the corresponding matrix. 
Given the verifier outputs, the ideal
ensemble estimates
\begin{equation}
\Pr\left(y_i=1\mid\mathbf{V}_{i\bullet}\right)
\label{eq:ensemble_posterior}
\end{equation}
and predicts the class with the larger posterior probability. Throughout this section, semi-supervision refers only to the ensemble stage: semi-supervised methods use labels for a subset of the rows of \(\mathbf{V}\), whereas unsupervised methods combine the verifier outputs without using ground-truth labels.

\subsection{Verifier Diversity Assumptions}
\label{subsec:conditional_independence}

Inferring the unknown labels from \(\mathbf{V}\) generally requires
assumptions concerning the accuracy and statistical diversity of the
verifiers. A commonly used assumption is joint conditional
independence~(JCI) given $y_i$, under which
\begin{equation}
p\left(\mathbf{V}_{i\bullet}\mid y_i\right)
=
\prod_{j=1}^{m}p\left(v_{ij}\mid y_i\right).
\label{eq:jci}
\end{equation}
Thus, after conditioning on the target label, the outputs of all
verifiers are assumed to be mutually independent.
A weaker assumption is triplet conditional independence~(TCI).

\begin{assumption}[TCI]
\label{ass:tci}
Every triplet of distinct verifiers to be conditionally
independent given $y_i$:
\begin{equation}
\begin{split}
&p\left(v_{ij},v_{ik},v_{i\ell}\mid y_i\right)\\
&\qquad =
p\left(v_{ij}\mid y_i\right)
p\left(v_{ik}\mid y_i\right)
p\left(v_{i\ell}\mid y_i\right),
\end{split}
\label{eq:tci}
\end{equation}
for all distinct \(j,k,\ell\).
\end{assumption}

Conditional-independence assumptions such as TCI are also widely used to enable ensemble construction without access to ground-truth labels~\cite{dawid1979maximum,parisi2014ranking,tenzer2022crowdsourcing, jaffe2015estimating}. Although these assumptions need not hold exactly in practice, they motivate constructing verifiers from different modalities and pretrained feature extractors, as well as investigating approaches that explicitly promote diversity among their predictions.

To characterize the reliability of each verifier, we define its soft
sensitivity and specificity. Since the verifier outputs are continuous,
we replace the corresponding conditional probabilities by conditional
expectations. For verifier \(j\), let
\begin{equation}
\psi_j
:=
\mathbb{E}\left[
\frac{1+\tilde v_{ij}}{2}
\,\middle|\,
y_i=1
\right],
\quad
\eta_j
:=
\mathbb{E}\left[
\frac{1-\tilde v_{ij}}{2}
\,\middle|\,
y_i=-1
\right].
\label{eq:soft_sens_spec}
\end{equation}
Here, \(\psi_j\) measures the average confidence assigned by verifier
\(j\) to the positive class over positive samples, whereas \(\eta_j\)
measures its average confidence in the negative class over negative
samples. When \(\tilde v_{ij}\in\{-1,1\}\), these definitions reduce to the
standard sensitivity and specificity,
\begin{equation}
\psi_j=\Pr(\tilde v_{ij}=1\mid y_i=1),
\quad
\eta_j=\Pr(\tilde v_{ij}=-1\mid y_i=-1).
\end{equation}
In terms of the original scores, $\psi_j=\mathbb{E}[v_{ij}\mid y_i=1]$ and $\eta_j=1-\mathbb{E}[v_{ij}\mid y_i=-1]$ for the soft transform: the mean score on each class, rather than the fraction of correct decisions at a threshold. They coincide with the sensitivity and specificity only for binary outputs, and a verifier that is correct but indecisive (scores close to 0.5) has soft values far below its thresholded counterparts. For the thresholded variants ($\tilde v_{ij}=g_\tau(v_{ij})$), they are the sensitivity and specificity at the learned thresholds.
Collecting these quantities across all verifiers, define
\(\boldsymbol{\psi}=[\psi_1,\ldots,\psi_m]^\top\) and
\(\boldsymbol{\eta}=[\eta_1,\ldots,\eta_m]^\top\).
The vector of balanced accuracy~(bAcc) is their elementwise mean,
\(\boldsymbol{\pi}=\frac{1}{2}(\boldsymbol{\psi}+\boldsymbol{\eta})\).

\begin{assumption}[Majority-better-than-random verifiers]
\label{ass:majority_better_random}
More than \(m/2\) entries of \(\boldsymbol{\pi}\) satisfy
\(\pi_j>1/2\).
\end{assumption}
The soft balanced accuracy $\pi_j$ below should accordingly not be confused with the bAcc at threshold 0.5 reported in Section~\ref{sec:results}. For soft scores, $\pi_j>1/2$ means that the mean score of verifier $j$ is higher on positive than on negative patients.
This assumption is widely used as an identifiability condition in the crowd-sourcing and ensemble-learning literature ~\cite{dawid1979maximum,kleindessner2018crowdsourcing, shaham2016deep,didwania2022unsupervised,ahsen2019unsupervised}.

\subsection{Ensemble Methods}
\label{subsec:ensemble_learning}

We compare the following unsupervised, semi-supervised, and oracle
ensemble methods. \textbf{Majority Vote (unsupervised):}
    Each verifier score is binarized at \(0.5\), and the class receiving
    the largest number of votes is selected. Equivalently,
    \[
    \widehat y_i^{\mathrm{MV}}
    =
    \operatorname{sign}
    \left(
    \sum_{j=1}^{m}
    \operatorname{sign} \left(2 v_{ij}-1\right)
    \right).
    \]
    All verifiers therefore contribute equally to the final prediction.
\textbf{Naive Ensemble (unsupervised):}
    The continuous verifier scores are averaged according to
    \(s_i^{\mathrm{NE}}=\frac{1}{m}\sum_{j=1}^{m}v_{ij}\).
    The positive class is selected when
    \(s_i^{\mathrm{NE}}\geq 0.5\). As in majority voting, all verifiers
    are assigned equal importance.

\textbf{WEAVER~\cite{saad2025shrinking} (semi-supervised):}
    uses a held-out labeled subset to estimate the
    class prior, adaptively binarize the verifier scores, and discard
    unsuitable verifiers. Its parameters are estimated by gradient
    descent on a method-of-moments~(MoM) objective derived under the JCI
    assumption.
\textbf{Logistic Regression (semi-supervised):}
    The verifier scores are treated as covariates in
    \begin{equation}
    \Pr\left(y_i=1\mid\mathbf{V}_{i\bullet}\right)
    =
    \sigma\left(
    \boldsymbol{\beta}^{\mathsf T}
    \mathbf{V}_{i\bullet}^{\mathsf T}
    +\beta_0
    \right),
    \end{equation}
    where \(\boldsymbol{\beta}\) and \(\beta_0\) are estimated using the
    labeled subset.
\textbf{Naive Bayes (semi-supervised):}
    Naive Bayes assumes JCI and estimates the posterior odds as
    \begin{equation}
    \label{eq:nb}
    \frac{
    \Pr\left(y_i=1\mid\mathbf{V}_{i\bullet}\right)
    }{
    \Pr\left(y_i=-1\mid\mathbf{V}_{i\bullet}\right)
    }
    =
    \frac{
    \Pr(y_i=1)\prod_{j=1}^{m}\Pr(v_{ij}\mid y_i=1)
    }{
    \Pr(y_i=-1)\prod_{j=1}^{m}\Pr(v_{ij}\mid y_i=-1)
    }.
    \end{equation}
    The required class and class-conditional probabilities are
    estimated from the labeled subset. Unlike the Naive Bayes baseline of~\cite{lee2026fuse}, which binarizes each verifier at its median, we do not binarize the verifier outputs; the
    scores $v_{ij}\in[0,1]$ are retained on their continuous scale, so that, in
    principle, a confident verifier contributes proportionally more evidence than a
    borderline one. Accordingly, each class-conditional is modeled as a
    univariate Gaussian,
    $\Pr(v_{ij}\mid y_i=c)=\mathcal{N}(v_{ij};\mu_j^{c},\sigma_j^{2,c})$
    for $c\in\{1,-1\}$, whose parameters are estimated by maximum
    likelihood over the labeled subset $S_L$:
    \begin{equation}
    \hat\mu_j^{c}=\frac{1}{|S_L^{c}|}\sum_{i\in S_L^{c}}v_{ij}, \qquad
    \hat\sigma_j^{2,c}=\frac{1}{|S_L^{c}|}\sum_{i\in S_L^{c}}
    \bigl(v_{ij}-\hat\mu_j^{c}\bigr)^{2}+\varepsilon ,
    \end{equation}
    where $S_L^{c}=\{i\in S_L : y_i=c\}$ and $\varepsilon=10^{-4}$ is a small constant added to the variance, which prevents degeneracy when a verifier is
    near-constant within a class. In practice, the trained heads produce scores concentrated near 0 and 1, so the Gaussian is only an approximation and the resulting posterior is nearly hard; this method should be read as a simple reference baseline. The class prior $\hat\pi=\Pr(y_i=1)$ is
    the empirical prevalence of the positive class in $S_L$. Taking
    logarithms in~\eqref{eq:nb}, the log posterior odds become
    \begin{equation}
    \begin{split}
    z_i={}&\log\frac{\hat\pi}{1-\hat\pi}
    -\frac{1}{2}\sum_{j=1}^{m}\Bigg[
    \frac{(v_{ij}-\hat\mu_j^{+})^{2}}{\hat\sigma_j^{2,+}}+\log\hat\sigma_j^{2,+}\\
    &-\frac{(v_{ij}-\hat\mu_j^{-})^{2}}{\hat\sigma_j^{2,-}}-\log\hat\sigma_j^{2,-}
    \Bigg],
    \end{split}
\end{equation}
    with the Gaussian normalizing constants $(2\pi)^{-1/2}$ canceling
    between the two classes, while the $\hat\sigma^{-1}$ factors do not.
    The reported score is the posterior probability
    $\Pr(y_i=1\mid V_{i\bullet})=\sigma(z_i)=(1+e^{-z_i})^{-1}$. All
    parameters are estimated once on $S_L$ and applied unchanged to the
    unlabeled and held-out test sets; predictions use a fixed threshold of
    $0.5$.
\textbf{Best Labeled Verifier~(BLV) (semi-supervised):} The verifier achieving the highest bAcc on the labeled set is selected, and its output alone determines the final prediction. Unlike the Oracle Best Verifier of~\cite{lee2026fuse}, which is chosen using the ground-truth labels of the evaluation data, BLV is chosen on $\mathcal{S}_L$ only. Since the verifier heads are trained on \(S_L\), several verifiers can reach the same (in-sample) bAcc; ties are broken by selecting the first of the tied verifiers in the fixed verifier ordering.
\textbf{BLV-CE (semi-supervised):} Identical to BLV, except for the
tie-breaking rule: among the verifiers that attain the highest balanced
accuracy on \(S_L\), the one with the lowest CE loss on \(S_L\) is
selected. 
The two variants therefore coincide whenever the best verifier is
unique, and differ only when bAcc on \(S_L\) is tied.

\subsection{FUSE}
\label{subsec:fuse}
Under conditional independence and the majority-better-than-random assumption, Jaffe et al.~\cite{jaffe2015estimating} showed that the verifier sensitivities and specificities can be identified from the second- and third-order centered moments of their predictions; the TCI-only form of these identities and their extension to real-valued scores are given in [~\cite{lee2026fuse}, Thm.~2.3 and App.~A.2]. For distinct verifier indices, these moments are defined as
\begin{equation}
\Sigma_{j_1,j_2}
=
\mathbb{E}\left[
\prod_{\ell=1}^{2}
\left(
\tilde v_{i j_\ell}-\mathbb{E}[\tilde v_{i j_\ell}]
\right)
\right],
\label{eq:fuse_covariance}
\end{equation}
and
\begin{equation}
T_{j_1,j_2,j_3}
=
\mathbb{E}\left[
\prod_{\ell=1}^{3}
\left(
\tilde v_{i j_\ell}-\mathbb{E}[\tilde v_{i j_\ell}]
\right)
\right].
\label{eq:fuse_tensor}
\end{equation}
The low-rank structure induced by TCI enables the sensitivity vector
\(\boldsymbol{\psi}\) and specificity vector
\(\boldsymbol{\eta}\) to be estimated using the method of moments. FUSE~\cite{lee2026fuse} additionally learns a threshold
\(\tau_j\) for each continuous verifier output, producing
\begin{equation}
\widetilde{v}_{ij}
= g_{\tau} (v_{ij}) := 
2\mathbb{I}\{v_{ij}\geq\tau_j\}-1.
\label{eq:fuse_threshold}
\end{equation}
The thresholds are selected to encourage the resulting binary
verifiers to satisfy TCI. In particular, under TCI, for a fixed
\(j_3\), the ratio
\(T_{j_1,j_2,j_3}/\Sigma_{j_1,j_2}\) should not depend on the
choice of \(j_1\) and \(j_2\). FUSE therefore minimizes
\begin{equation}
\mathcal{L}_{\mathrm{TCI}}(\boldsymbol{\tau})
=
\sum_{j_3=3}^{m}
\operatorname{Var}_{1\leq j_1<j_2<j_3}
\left(
\frac{\widehat{T}_{j_1,j_2,j_3}}
     {\widehat{\Sigma}_{j_1,j_2}}
\right),
\label{eq:fuse_tci_loss}
\end{equation}
where \(\widehat{\Sigma}_{j_1,j_2}\) and
\(\widehat{T}_{j_1,j_2,j_3}\) are empirical estimates computed from
the finite set of unlabeled samples. By~[\cite{lee2026fuse}, Prop.~2.4], $\mathcal{L}_{\mathrm{TCI}}=0$ under TCI, so a large value certifies a violation of TCI, whereas a small value does not prove that TCI holds.

After learning the thresholds, FUSE estimates
\(\boldsymbol{\psi}\), \(\boldsymbol{\eta}\), and the class-imbalance
parameter \(b=\mathbb{E}[y_i]\) using the method of moments. For each
triplet \(j_1,j_2,j_3\), the posterior probability is then approximated
using
\begin{equation}
\begin{split}
&\widehat{p}_{j_1,j_2,j_3}(y_i=y)
\propto
(1+\widehat{b}y)\\
&\quad\times
\prod_{\ell=1}^{3}
\Big[
1-y\widetilde{v}_{i j_\ell}
+\widetilde{v}_{i j_\ell}
\big(
(1+y)\widehat{\psi}_{j_\ell}
-(1-y)\widehat{\eta}_{j_\ell}
\big)
\Big],
\end{split}
\label{eq:fuse_triplet_posterior}
\end{equation}
for \(y\in\{-1,1\}\), followed by normalization over the two classes.
The positive-class posterior estimates are averaged over all verifier
triplets:
\begin{equation}
\widehat{p}_i
=
\binom{m}{3}^{-1}
\sum_{1\leq j_1<j_2<j_3\leq m}
\widehat{p}_{j_1,j_2,j_3}(y_i=1).
\label{eq:fuse_average_posterior}
\end{equation}

Under TCI,~\eqref{eq:fuse_triplet_posterior} follows from the conditional-independence factorization for outputs
in $\{-1,1\}$~\cite[Prop.~C.1]{lee2026fuse}; for the soft variants, where
$\tilde v_{ij}\in[-1,1]$, we use it as an approximation, whereas the moment identities
themselves extend to real-valued scores~\cite[App.~A.2]{lee2026fuse}.
Finally, FUSE fits a logistic-regression ensemble $f_\theta$ on the verifier outputs by maximizing the estimated accuracy $\widehat{\mathrm{Acc}}(\theta)=\sum_i(2\hat p_i-1)\,\hat f_\theta(V_{i\bullet})$~\cite{lee2026fuse}, where $\hat f_\theta\in\{-1,1\}$ is the hard prediction. This is the agreement between the predictions and the pseudo-labels $\mathrm{sign}(2\hat p_i-1)$, weighted by $|2\hat p_i-1|$; Section~\ref{subsec:fuse_impl} describes how we optimize it. The resulting ensemble $f_{\theta^\star}$ regularizes the triplet-based probability estimates and provides the final classification probabilities.
In the original FUSE setting, the response with the highest predicted correctness is selected. In our classification setting, no response selection is performed; instead, the method returns a final estimated class probability for each patient.

In addition to using the TCI criterion for learning verifier thresholds in~\eqref{eq:fuse_tci_loss}, we also investigate whether promoting TCI directly during verifier construction improves the subsequent ensemble. Specifically, when training the classification heads, we augment the standard classification loss with a TCI regularization term that utilizes the larger unlabeled data,
\begin{equation}
\mathcal{L}_{\mathrm{train}}
=
\mathcal{L}_{\mathrm{class}}
+
\lambda \mathcal{L}_{\mathrm{TCI}},
\label{eq:tci_training_loss}
\end{equation}
where \(\mathcal{L}_{\mathrm{class}}\) is the class-weighted CE loss on the labeled set $\mathcal{S}_L$, summed over the verifiers, $\mathcal{L}_{\mathrm{TCI}}$ is evaluated on the verifier outputs over
the unlabeled set $\mathcal{S}_U$ only (the test fold is never used), and
$\lambda\ge 0$ controls the strength of the TCI regularization. All heads are trained
jointly, since $\mathcal{L}_{\mathrm{TCI}}$ couples the $m$ verifiers through their
joint moments, while the extractors $\phi_j$ remain frozen. Here, \(\mathcal{L}_{\mathrm{TCI}}\) is evaluated on the continuous learned verifier
outputs \(\widetilde v_{ij} = 2v_{ij}-1\), centered on their $\mathcal{S}_U$ mean, rather than on thresholded outputs, so that it is
differentiable with respect to the learned parameters. Unlike the threshold-optimization step in FUSE, where~\eqref{eq:fuse_tci_loss} is minimized with respect to the verifier thresholds after the verifiers have been trained, here the TCI term is incorporated directly into the verifier-training objective to encourage statistically diverse predictions during construction.

We evaluate four variants of the FUSE framework: \textbf{FUSE-MoM}, which uses MoM estimation without learned thresholding or the additional predictor; \textbf{FUSE-TCI}, which includes learned verifier thresholding through the TCI loss but omits the additional predictor; \textbf{FUSE-Predictor}, which applies the additional predictor without learned thresholding; and \textbf{FUSE-TCI-Predictor}, which combines TCI-based thresholding with the additional predictor. FUSE-TCI-Predictor corresponds to FUSE as presented in~\cite{lee2026fuse}, adapted to patient-level classification (Section~\ref{subsec:fuse_impl}); the other three variants are ablations of it. The variants without learned thresholds (FUSE-MoM and FUSE-Predictor) apply the moment estimators and the posterior in~\eqref{eq:fuse_triplet_posterior} to the soft scores $\tilde v_{ij}=2v_{ij}-1$ (for the moments, following the real-valued extension in \cite[App.~A.2]{lee2026fuse}, whereas FUSE-TCI and FUSE-TCI-Predictor apply them to the thresholded scores $\tilde v_{ij}=g_\tau(v_{ij})$. In both predictor variants, $f_\theta$ is fit on the original scores $v_{ij}$. All variants are fully unsupervised, as they require no ground-truth labels during ensemble construction, which is a key feature of FUSE.

\subsection{Full-Label Reference Baselines}

To assess the effect of estimating verifier statistics without labels, we also consider two full-label reference baselines. These methods use the ground-truth labels of the entire dataset, including the labeled set, unlabeled set and test set, and are therefore not applicable in practice.

The first baseline, denoted \textbf{Full-Label Triplet}, computes the sensitivity and specificity vectors \(\boldsymbol{\psi}\) and \(\boldsymbol{\eta}\), together with the class-imbalance parameter, directly from the complete labeled dataset. These quantities are substituted into the triplet posterior in~\eqref{eq:fuse_triplet_posterior}, and the resulting probabilities are averaged across all verifier triplets as in~\eqref{eq:fuse_average_posterior}.
The second baseline, denoted \textbf{Full-Label MLE}, estimates \(\boldsymbol{\psi}\) and \(\boldsymbol{\eta}\) from the same complete dataset, but replaces the triplet-averaged
posterior with the joint maximum-likelihood decision rule over all $m$ verifiers.
Let $u_{ij}\in\{-1,+1\}$ denote the binarized vote of verifier $j$ on sample $i$.
Under the JCI assumption the class-conditional likelihood factorizes across
verifiers, and the log-likelihood ratio between the two hypotheses is affine in
the votes~\cite{jaffe2015estimating}, giving
\begin{equation}
\label{eq:mle}
\hat{y}^{\mathrm{MLE}}_i=\operatorname{sign}
\left(\sum_{j=1}^{m}\alpha_j\,u_{ij}+\beta\right),
\end{equation}
where the per-verifier weight and the bias are
\begin{equation}
\begin{aligned}
\label{eq:mle-coeffs}
\alpha_j = \tfrac12\log\frac{\psi_j\,\eta_j}{(1-\psi_j)(1-\eta_j)},\\
\beta=\sum_{j=1}^{m}\beta_j,\quad
\beta_j=\tfrac12\log\frac{\psi_j(1-\psi_j)}{\eta_j(1-\eta_j)}.
\end{aligned}
\end{equation}

Each coefficient admits a direct interpretation:
$\alpha_j\geq 0$ if and only if $\psi_j+\eta_j\geq 1$, so that every verifier
performing better than chance receives a positive weight, whereas $\beta_j=0$ if and only if $\psi_j=\eta_j$ or $\psi_j+\eta_j=1$. A verifier at chance level ($\psi_j+\eta_j=1$) is uninformative ($\alpha_j=\beta_j=0$), so the bias is driven by verifiers that are better than chance and have asymmetric sensitivity and specificity. 
Eq.~\eqref{eq:mle} is the maximum-likelihood rule, which implicitly assumes equal class
priors; adding the log prior odds $\log\frac{1+b}{1-b}$ to its argument gives the
maximum a posteriori (MAP) rule. We report the maximum-likelihood form because it is the Bayes rule for balanced accuracy, the metric we report. Under class imbalance, as in the
malignancy task, the MAP rule would shift decisions toward the majority class, as
expected for a rule that maximizes accuracy rather than balanced accuracy.

The Bernoulli likelihood underlying~\eqref{eq:mle} is
defined only for binary votes, whereas our verifiers emit continuous scores
$v_{ij}\in[0,1]$. We therefore evaluate two additional variants. In Full-Label MLE
the votes are hardened at each verifier's median score,
$u_{ij}=\operatorname{sign}(v_{ij}-\operatorname{median}_i v_{ij})$, following the median binarization used for the Naive Bayes baseline of~\cite{lee2026fuse}; this is the literal maximum-likelihood rule, and
$\psi_j,\eta_j$ reduce to the counting estimators $P(u_j{=}1\mid y{=}1)$ and
$P(u_j{=}-1\mid y{=}-1)$. Because the median forces every verifier to fire on
approximately half of the cohort, this convention is poorly matched to a low
prevalence setting; we therefore include {\bf Full-Label MLE (0.5)}, identical
except that the votes are hardened at the default decision point
$u_{ij}=\operatorname{sign}(v_{ij}-\tfrac12)$, to isolate the cost of the median
convention itself. Finally, {\bf Full-Label MLE (soft)} evaluates the same
linear rule at the soft margin $u_{ij}=2v_{ij}-1\in[-1,1]$, with $\psi_j$ and
$\eta_j$ given by the corresponding class-conditional moments
$\psi_j=\tfrac{1}{2}(\mathbb{E}[u_j\mid y{=}1]+1)$ and
$\eta_j=\tfrac{1}{2}(1-\mathbb{E}[u_j\mid y{=}-1])$. This variant coincides
exactly with {Full-Label MLE} on binary input, but is not itself a maximum-likelihood estimator, since the Bernoulli likelihood is not defined for non-binary
votes; we report it because it shares its parameter estimates with Full-Label
Triplet, making the pair a controlled comparison of the decision rule alone. In
all variants the hardening threshold is computed once on the full cohort and
applied to every set, so that a sample is binarized identically regardless of
which set it belongs to, and $\psi_j,\eta_j$ are clipped to
$[\epsilon,1-\epsilon]$ with $\epsilon=10^{-3}$ to keep~\eqref{eq:mle-coeffs}
finite when a verifier is perfectly accurate on one class. Scores are reported as $\sigma(\cdot)$ of the argument of~\eqref{eq:mle}; this monotone transformation leaves threshold-free metrics unchanged, and a threshold of $0.5$ recovers~\eqref{eq:mle} exactly. It is a score, not a calibrated posterior probability.

All of these baselines require labels unavailable in practice and serve only as
references for the case in which verifier sensitivities and specificities are
known. This motivates the unsupervised estimators of Jaffe et al.~\cite{jaffe2015estimating}
and FUSE~\cite{lee2026fuse}, which recover these quantities from unlabeled verifier
predictions.

\section{Multimodal Breast Imaging Study}
\label{sec:breast_imaging}

\subsection{Dataset}
\label{subsec:dataset_tasks}

We use the MM BC dataset introduced in our previous work~\cite{kvich2026multi}. The data were retrospectively collected from digital records at Rabin 
Center--Beilinson Hospital and include women who underwent MG and US examinations within a six-month interval. Malignant diagnoses were confirmed within six months of the MG examination, whereas benign and normal cases required at least two years of follow-up. The cases were reviewed and categorized by radiologists as malignant, benign, or normal. When bilateral data were unavailable, a single breast was selected for each patient together with its corresponding diagnosis. The label table lists 1{,}847 unique patients. We retained the 1{,}594 patients for whom a US examination and all four MG views (CC and MLO, conventional and C-View) were available; 22 patients lacked one or both examinations and 231 lacked at least one MG view. The MG-view requirement excluded 3.6\% of the normal, 15\% of the benign, and 32\% of the malignant patients, so the retained cohort is not a random sample of the label table (the malignant share falls from 9.9\% to 7.3\%). The acquisition systems are described in~\cite{kvich2026multi}.

The MG data predominantly originated from Hologic systems, with additional examinations acquired using Siemens devices. For each patient, the MG input comprises four images: the mediolateral oblique and craniocaudal views from conventional two-dimensional MG, together with the corresponding synthesized C-View images derived from DBT. Although multiple US images were available for most patients, and their number depends strongly on the class (median of 19 images for normal patients versus 3 for benign and malignant ones), a single US image was selected for each patient: the first image in the
filename order of the patient's folder. The selection is automatic and deterministic;
no lesion localization, region of interest or radiologist input was used, so the selected
image need not show the lesion. The US data were acquired using systems from several vendors, primarily the Siemens ACUSON S2000 and the SuperSonic MACH~30. Images containing potentially confounding visual cues were excluded, including MG images with surgical clips, pacemakers, or scar markers and US images containing annotations or Doppler information. Vendor-specific preprocessing was applied to remove extraneous image regions and retain the clinically relevant content.

The final MM cohort contains 117 malignant, 810 benign, and 667 normal cases (malignant prevalence 7.3\%, abnormal prevalence 58.2\%). We consider two patient-level binary classification tasks, which correspond to two
successive decisions in the breast imaging workflow. The first distinguishes normal cases from abnormal cases, where the abnormal class combines benign and malignant findings; it corresponds to a triage decision, namely whether an examination contains
any finding that requires further assessment by a radiologist or can be regarded as
normal. The second distinguishes malignant cases from nonmalignant cases, where the nonmalignant class combines normal and benign findings; it corresponds to the
diagnostic decision of whether malignancy is suspected, which is harder because
malignant cases are rare and benign findings can resemble them. Both tasks are
evaluated retrospectively. All data partitions are formed at the patient level to ensure that images from the same patient do not appear in different subsets.

\subsection{Verifier Training and Experimental Protocol}
\label{subsec:exp_protocol}

For each modality, verifiers are constructed from the eight pretrained feature
extractors $\phi_j$ listed in Table~\ref{tab:backbones}, spanning convolutional,
vision-transformer, and domain-specific architectures. Applying the same eight
extractors to both modalities yields \(m=16\) verifiers for the pooled
MM bank and \(m=8\) for each SM bank.
Among these, BiomedCLIP and RAD-DINO are pretrained on biomedical and
radiology-domain data respectively, while the remaining backbones are
pretrained on large natural images public datasets; this domain contrast is one source of the
verifier diversity exploited in Section~\ref{sec:results}.

\begin{table}[t]
\centering
\footnotesize
\setlength{\tabcolsep}{2pt}
\caption{Pretrained feature extractors used to
construct verifiers. MAE: masked autoencoder; distill.: knowledge
distillation.}
\label{tab:backbones}
\begin{tabular}{lllcc}
\toprule
Backbone & Family & Objective & Dim. & Params \\
\midrule
ResNet-50~\cite{he2016deep,wightman2021resnet}       & CNN         & Supervised   & 2048 & 25.6M \\
EfficientNet-B0~\cite{tan2019efficientnet,wightman2021resnet} & CNN         & Supervised   & 1280 & 5.3M  \\
ViT-B/16~\cite{dosovitskiy2021image,steiner2021train} & Transformer & Supervised   & 768  & 86M   \\
ConvNeXt-Tiny~\cite{liu2022convnet}    & CNN         & Supervised   & 768  & 28M   \\
DINOv2 ViT-S/14~\cite{oquab2024dinov2} & Transformer & Self-sup.\ (distill.) & 384 & 21M \\
MAE ViT-B/16~\cite{he2022masked}       & Transformer & Self-sup.\ (MAE)      & 768 & 86M   \\
BiomedCLIP~\cite{zhang2023biomedclip}  & Transformer & Contrastive (img--text) & 512 & 86M \\
RAD-DINO~\cite{perezgarcia2024raddino} & Transformer & Self-sup.\ (distill.)  & 768 & 86.6M \\
\bottomrule
\end{tabular}
\end{table}

To assess whether the linear separability assumed by verification-based
inference methods is sufficient, or whether additional per-verifier
capacity yields more informative scores for downstream ensembling, we
compare two head architectures for \(h_j\)
(Section~\ref{subsec:verifier_construction}). Each head is trained with the objective~\eqref{eq:tci_training_loss}: CE on $\mathcal{S}_L$ and, for $\lambda>0$, the TCI term on $\mathcal{S}_U$, jointly across all verifiers, while \(\phi_j\) remains frozen. Training uses full-batch Adam (learning rate $10^{-3}$, weight decay
$10^{-4}$) for 800 epochs, on features that are mean-pooled per patient and standardized
with the statistics of $\mathcal{S}_L$. The CE term is weighted by inverse
class frequency in $\mathcal{S}_L$, $w_c=N/(2n_c)$. For $\lambda>0$ the TCI term
of~\eqref{eq:tci_training_loss} is switched on after the first 300 epochs and the remaining 500 epochs continue
from the same weights and optimizer state, so $\lambda=0$ and $\lambda>0$ differ only in
this term. The final weights are used (no early stopping or validation set), and in
$\mathcal{L}_{\mathrm{TCI}}$ the verifiers are ordered by modality and backbone name. In
the MLP heads, dropout (0.1) is active in both training passes.
We consider \(d=1\), a single linear layer with two outputs followed by a softmax
(equivalently, a sigmoid of a linear function), and
\(d=3\), a multilayer perceptron with three hidden layers
(\(512\)-\(256\)-\(128\) units) followed by a linear readout; \(d=1\) is
the default configuration used throughout unless stated otherwise.

Labeled, unlabeled, and test partitions are formed via patient-level $K$-fold CV: for each fold, $n_L$ folds form $\mathcal{S}_L$, $n_T$ folds form the test set, and the remaining folds form $\mathcal{S}_U$, rotating across all $K$ folds to yield pooled out-of-fold predictions over the full cohort. The supervision level $\rho = n_L/K$ is realized with $K=10$ ($n_L=n_T=1$; about 159, 159, and 1{,}276 patients in $\mathcal{S}_L$, the test set, and $\mathcal{S}_U$) for $\rho=10\%$, and with $K=20$ ($n_L=1$, $n_T=2$; about 80, 159, and 1{,}355 patients) for $\rho=5\%$, where the larger test set keeps its size comparable to the $\rho=10\%$ setting and each patient is tested twice.
The \(\rho=90\%\) configuration uses \(K=10\), \(n_L=9\): nine folds
are assigned to \(S_L\) and one to the test set, leaving no folds for
\(S_U\). This corresponds to full supervision of the training pool; to
keep the ensemble methods' input format unchanged, we set
\(S_U \equiv S_L\), so the unsupervised and semi-supervised ensembles
are fit and evaluated on the same labeled data used to train the
verifiers. The same fold partitions are reused across the
modality-bank comparison below so that arms remain patient-matched.

The verifier set is further partitioned by acquisition modality into
\(M\in\{\text{MM},\text{US},\text{MG}\}\): the pooled MM bank
(\(m=16\), default), the US-only bank (\(m=8\)), and the MG-only bank
(\(m=8\)). This partition operationalizes the conditional-independence
assumptions of Section~\ref{subsec:conditional_independence} across
modality, rather than backbone architecture alone.

Table~\ref{tab:exp-config} summarizes the four protocol axes and their
default values, grouped by role. Task and supervision level jointly
define the primary configurations reported in Section~\ref{sec:results};
head depth and modality bank are varied as secondary ablations within
each, reported as accompanying variant tables. Every result is denoted
\(\langle \text{task}, \rho, d, M \rangle\).

\begin{table}[H]
\centering
\caption{Experimental configuration axes.}
\label{tab:exp-config}
\begin{tabular}{ll}
\toprule
Axis & Values \\
\midrule
Task                 & Normal vs Abnormal, Malignant vs Nonmalignant \\
Supervision \(\rho\)   & 5\%, 10\%, 90\%        \\
\cmidrule(lr){1-2}
Head depth \(d\)        & 1 (linear), 3 (MLP) \\
Modality bank \(M\)     & MM, US, MG          \\
\bottomrule
\end{tabular}
\end{table}

\subsection{FUSE Implementation Details}
\label{subsec:fuse_impl}

This subsection specifies how the thresholding and the additional
predictor of Section~\ref{subsec:fuse} are fit in practice. Both steps use only the
frozen verifier scores on \(S_U\). Relative to~\cite{lee2026fuse}, which estimates all quantities on the $N$ candidate responses of a single query that it then ranks (a transductive setting, see its Appendix~D), we estimate $\psi_j$, $\eta_j$ and $b$ once from the patients in $\mathcal{S}_U$ and apply them unchanged to the test patients. The moment identities (Section~\ref{subsec:fuse}), the TCI objective~\eqref{eq:fuse_tci_loss}, the triplet posterior
~\eqref{eq:fuse_triplet_posterior}--~\eqref{eq:fuse_average_posterior} and the estimated-accuracy objective of the predictor are those of~\cite{lee2026fuse}; the threshold search, the moment-estimation details below, the
predictor optimization and the treatment of verifiers (no dropping) are our
implementation choices.

\textit{TCI thresholding.} We minimize \(\mathcal{L}_{\mathrm{TCI}}(\boldsymbol{\tau})\)
of~\eqref{eq:fuse_tci_loss} by coordinate descent, with two passes over the
verifiers in a fixed order. A candidate threshold replaces the current one only if
it strictly lowers the loss. The candidates for each \(\tau_j\) are seven quantiles
of the verifier's own scores on \(S_U\) (\(0.15\), \(0.267\), \(0.383\), \(0.5\),
\(0.617\), \(0.733\), \(0.85\)), and the search starts from the median. For
stability, the denominator in~\eqref{eq:fuse_tci_loss} is replaced by
\(\operatorname{sign}(\widehat\Sigma_{j_1,j_2})\max(|\widehat\Sigma_{j_1,j_2}|,\delta)\)
with \(\delta=0.05\), and the moments are computed from the binarized scores
after centering them on \(S_U\). To reduce the cost, the loss is evaluated on a
random subsample of 600 patients of \(S_U\) (fixed seed, without replacement),
which applies in all settings since \(|S_U|\ge1274\). The selected \(\boldsymbol{\tau}^\star\) is
then held fixed: it binarizes all of \(S_U\), on which the MoM estimates are
computed, and it is applied unchanged to the test patients.

\emph{Moment estimation.} As in~\cite{lee2026fuse}, $\psi_j$, $\eta_j$ and $b$ are obtained from the moment identities of Section~\ref{subsec:fuse}, here applied to the transformed scores $\tilde v_{ij}$ with empirical moments computed on $\mathcal{S}_U$. For the finite-sample estimation of the rank-one factors we use the following robust aggregation: $|u_j|$ is the square root of the median of $\Sigma_{ji}\Sigma_{jk}/\Sigma_{ik}$ over all pairs $i<k$ of the other verifiers (positive ratios only), and $b$ is obtained from the median over all triplets of $T_{ijk}/(u_iu_ju_k)$, which equals $-2b/\sqrt{1-b^2}$ under TCI, clipped to $[-0.98,0.98]$. Since~\cite{lee2026fuse} does not specify a finite-sample estimator, this aggregation is our choice, and the guarantees of~\cite{lee2026fuse} refer to the population moments. The sign ambiguity of the moment estimates is resolved by orienting each verifier according to its covariance with the verifier of largest estimated reliability, and flipping all orientations if most verifiers would otherwise have estimated balanced accuracy below $1/2$ (Assumption~\ref{ass:majority_better_random}). Unlike~\cite{lee2026fuse}, which drops verifiers with estimated balanced accuracy below $1/2$, we keep all $m$ verifiers in the posterior; dropping them changes the pooled bAcc by less than one point in the settings of
Table~\ref{tab:drop} (Appendix~\ref{app:diagnostics}).

\textit{Predictor.} The estimated-accuracy objective of FUSE~\cite{lee2026fuse} rewards \(f_\theta\) for
agreeing with the pseudo-labels, weighted by their confidence \(|2\widehat p_i-1|\).
Since it depends on hard predictions, it is piecewise constant in $\theta$ and cannot be optimized by gradient descent; ~\cite{lee2026fuse} does not specify the optimizer. We therefore maximize its logistic surrogate, which is our modification of ~\cite{lee2026fuse}. The predictor
\(f_\theta(\mathbf{v})=\sigma(\boldsymbol{\theta}^{\mathsf T}\mathbf{v}+b)\) is trained on \(S_U\) by
weighted logistic regression to the hard pseudo-labels
\(\mathbb{I}\{\widehat p_i>0.5\}\), with sample weights \(|2\widehat p_i-1|\) rescaled to mean
one. The inputs are the original soft scores \(v_{ij}\in[0,1]\) (not standardized), as in~\cite{lee2026fuse}, also
for FUSE-TCI-Predictor, where the binarization only enters through \(\widehat p_i\). The
loss is minimized by full-batch gradient descent (500 iterations, learning rate
0.5, initialization at zero) with an \(\ell_2\) penalty of \(10^{-3}\) on
\(\boldsymbol{\theta}\) and an unpenalized intercept. The fitted
\((\boldsymbol{\theta}^\star,b^\star)\) is then fixed, and a test patient is classified as
positive when \(f_{\theta^\star}\ge0.5\). 
At \(\rho=90\%\), where \(S_U\equiv S_L\), both steps are applied to the same
patients on which the heads were trained, so the verifier scores they use are in-sample. This simple predictor, with relatively few degrees of freedom, also enables us to later analyze the contribution of each verifier through its associated weight.

\section{Experimental Results and Analysis}
\label{sec:results}

We report bAcc, area under the ROC curve (AUC),
accuracy, recall, precision, and F1 score on the held-out test folds, as
mean \(\pm\) standard deviation over the $K$ folds (population standard deviation, i.e., normalized by $K$). Class predictions use a
fixed decision threshold of 0.5 for all methods; AUC is threshold-free.

Each subsection fixes the classification task and the supervision level
\(\rho\), and ranks all evaluated configurations by test bAcc.
A configuration is a combination of one of eleven ensemble methods
(majority vote, naive ensemble, BLV, BLV-CE, Gaussian naive Bayes, logistic
regression, WEAVER, and the four FUSE variants), one of four bank and head
settings (MM with linear heads, MM with three-layer MLP heads,
US-only with linear heads, and MG-only with linear
heads), and one of six values of the TCI loss weight
\(\lambda\in\{0,0.1,0.2,0.3,0.5,1\}\), which is used in training the verifier
heads of all methods (Sections~\ref{subsec:exp_protocol}
and~\ref{subsec:fuse}). This gives \(11\times4\times6=264\) configurations
at each supervision level. The ranking is descriptive (configurations are ranked on the same test folds on which they are reported) and since the differences among the top rows are comparable to the variability across folds, their exact order should not be over-interpreted.

Each table lists the ten highest-ranked configurations, followed by the best
US-only and MG-only configurations with their actual ranks when they do not
appear among the top ten, and the full-label oracle references, which use the
labels of the entire dataset and are therefore unranked and serve only as
upper references. Where shown, the last row is the best configuration in the
edge case \(\rho=90\%\), which is evaluated separately because there
\(S_U\equiv S_L\) and the unsupervised ensemble no longer benefits from a
large unlabeled set; it is not counted among the 264 configurations.

\subsection{Normal vs.\ Abnormal at 10\% Supervision}
\label{subsec:res_abn10}

Table~\ref{tab:abn10_rank} ranks all evaluated configurations
at the default supervision level \(\rho=10\%\) (10 folds) by test bAcc. We report the mean performance across folds together with the corresponding standard deviation.
FUSE-Predictor on the MM with linear heads and \(\lambda=0\) ranks first, with \(92.8\pm1.0\%\) bAcc and \(97.1\pm0.9\%\) AUC. The seven highest-ranked configurations are all FUSE-Predictor variants, also means that all are unsupervised ensemble. The value of \(\lambda\) has little effect (bAcc spans \(92.3\)--\(92.8\%\) across the six values with linear heads) and neither does the head depth (MLP heads: \(92.4\%\), rank 6). The semi-supervised approach WEAVER is close behind (\(92.2\%\), rank 9).
The SM banks rank lower. The best US-only configuration
(FUSE-MoM, rank 22) reaches \(91.5\pm2.0\%\) bAcc, \(1.3\) points below the best
MM configuration, whereas the best MG-only configuration (FUSE-MoM,
rank 182) reaches only \(68.3\pm3.9\%\) bAcc and \(75.0\pm4.9\%\) AUC. Consistent with clinical practice, as US is commonly used to detect breast findings in general, and this advantage has also been reflected in the performance of learning-based models~\cite{kvich2026multi}.

Beyond classification performance, the ensemble weights provide interpretability by revealing how strongly the final prediction within FUSE relies on each verifier.
The learned
weights of the best method (FUSE-Predictor) are shown in Fig.~\ref{fig:weights_abn}(a) and follow the clinical intuition: the US verifiers receive on
average \(71\%\) of the total weight (\(0.713\pm0.061\)), while each MG
verifier receives a small and similar weight. Although the MG verifiers receive lower weights, their contributions remain meaningful and improve the overall performance, as evidenced by the comparison with the corresponding SM ensembles. The MLP-based heads appear only rarely among the top-performing configurations, suggesting that the simpler linear heads are generally sufficient, and often preferable, in the limited-label setting.

The best configuration performs within the fold-to-fold variability of the strongest full-label reference, Full-Label MLE (soft), which achieves \(93.5\pm1.2\%\).
At \(\rho=90\%\), the best configuration is the naive ensemble
(\(94.7\pm1.2\%\) bAcc, \(98.3\pm0.9\%\) AUC), \(1.9\) points above the best 10\%
configuration.
Our previous work~\cite{kvich2026multi} addressed the three-way classification problem with a fully supervised classifier that used all the US images of each patient, so its class-specific AUCs are not directly comparable with the binary tasks considered here. To compare with a supervised alternative under identical conditions, we trained two supervised classifiers on the concatenated frozen features of all verifiers, using the same folds and labeled subsets (Appendix~\ref{app:concat}). At $\rho=10\%$, FUSE-Predictor reaches a balanced accuracy of 92.8\%, versus 88.4\% for a linear head trained like our verifiers and 91.5\% for a logistic regression with tuned regularization; with $\rho=90\%$ the supervised classifiers are 1--2 points better. The advantage of the ensemble is therefore one of label efficiency.

\begin{table*}[ht]
\centering
\scriptsize
\setlength{\tabcolsep}{3pt}
\caption{Normal vs.\ abnormal at \(\rho=10\%\): configurations ranked by test bAcc (mean \(\pm\) std across folds, in \%).}
\label{tab:abn10_rank}
\begin{tabular}{clcllcccccccc}
\toprule
Rank & Method & \(\rho\) (\%) & Bank & Head & \(\lambda\) & bAcc & AUC & Acc & Recall & Precision & F1 \\
\midrule
1 & FUSE-Predictor & 10 & MM & linear & 0 & 92.8$\pm$1.0 & 97.1$\pm$0.9 & 92.8$\pm$0.9 & 92.9$\pm$2.6 & 94.8$\pm$2.3 & 93.8$\pm$0.8 \\
2 & FUSE-Predictor & 10 & MM & linear & 0.5 & 92.6$\pm$1.3 & 97.0$\pm$0.9 & 92.5$\pm$1.4 & 91.9$\pm$3.4 & 95.1$\pm$2.2 & 93.4$\pm$1.3 \\
3 & FUSE-Predictor & 10 & MM & linear & 0.1 & 92.5$\pm$1.5 & 97.1$\pm$0.9 & 92.4$\pm$1.5 & 91.8$\pm$3.1 & 95.1$\pm$2.2 & 93.3$\pm$1.4 \\
4 & FUSE-Predictor & 10 & MM & linear & 0.3 & 92.5$\pm$1.3 & 97.0$\pm$0.9 & 92.4$\pm$1.4 & 91.8$\pm$3.4 & 95.1$\pm$2.2 & 93.3$\pm$1.3 \\
5 & FUSE-Predictor & 10 & MM & linear & 0.2 & 92.5$\pm$1.5 & 97.0$\pm$0.9 & 92.3$\pm$1.6 & 91.8$\pm$3.1 & 95.0$\pm$2.3 & 93.3$\pm$1.4 \\
6 & FUSE-Predictor & 10 & MM & MLP & 0 & 92.4$\pm$1.2 & 96.6$\pm$1.1 & 92.5$\pm$1.0 & 92.7$\pm$2.0 & 94.4$\pm$2.2 & 93.5$\pm$0.9 \\
7 & FUSE-Predictor & 10 & MM & linear & 1 & 92.3$\pm$1.2 & 96.9$\pm$0.9 & 92.2$\pm$1.3 & 91.5$\pm$3.3 & 95.0$\pm$2.2 & 93.1$\pm$1.2 \\
8 & FUSE-TCI-Predictor & 10 & MM & linear & 1 & 92.2$\pm$1.7 & 96.8$\pm$1.0 & 92.0$\pm$1.7 & 90.6$\pm$2.8 & 95.4$\pm$2.4 & 92.9$\pm$1.6 \\
9 & WEAVER & 10 & MM & linear & 0.1 & 92.2$\pm$1.8 & 96.8$\pm$1.1 & 92.3$\pm$1.5 & 93.1$\pm$2.4 & 93.8$\pm$2.9 & 93.4$\pm$1.3 \\
10 & WEAVER & 10 & MM & MLP & 0.3 & 92.1$\pm$1.7 & 96.1$\pm$1.4 & 92.2$\pm$1.7 & 92.4$\pm$2.7 & 94.0$\pm$2.2 & 93.2$\pm$1.5 \\
\cmidrule(lr){1-12}{\textit{SM methods}} \\
22 & FUSE-MoM & 10 & US & linear & 0.5 & 91.5$\pm$2.0 & 96.5$\pm$1.0 & 91.3$\pm$2.2 & 90.5$\pm$4.1 & 94.5$\pm$2.3 & 92.4$\pm$2.1 \\
182 & FUSE-MoM & 10 & MG & linear & 0 & 68.3$\pm$3.9 & 75.0$\pm$4.9 & 67.9$\pm$3.9 & 65.9$\pm$5.9 & 75.8$\pm$3.9 & 70.4$\pm$4.2 \\
\cmidrule(lr){1-12}
\multicolumn{12}{l}{\textit{Oracle methods}} \\
-- & Full-Label MLE (soft) & 10 & MM & linear & 0 & 93.5$\pm$1.2 & 97.0$\pm$1.1 & 93.5$\pm$1.2 & 93.5$\pm$2.8 & 95.3$\pm$2.1 & 94.3$\pm$1.1 \\
-- & Full-Label Triplet & 10 & MM & linear & 0.5 & 92.9$\pm$1.4 & 97.0$\pm$1.0 & 93.1$\pm$1.1 & 94.1$\pm$2.5 & 94.2$\pm$2.7 & 94.1$\pm$0.9 \\
-- & Full-Label MLE (0.5) & 10 & MM & linear & 0.1 & 92.7$\pm$1.4 & 97.0$\pm$1.1 & 92.7$\pm$1.3 & 92.7$\pm$2.8 & 94.8$\pm$2.4 & 93.7$\pm$1.2 \\
\midrule
\multicolumn{12}{l}{\textit{Full supervision}} \\
1 & Naive ensemble & 90 & MM & linear & 1 & 94.7$\pm$1.2 & 98.3$\pm$0.9 & 94.7$\pm$1.4 & 94.6$\pm$3.1 & 96.2$\pm$1.7 & 95.4$\pm$1.3 \\
\bottomrule
\end{tabular}
\end{table*}

\subsection{Normal vs.\ Abnormal at 5\% Supervision}
\label{subsec:res_abn5}

We repeat the evaluation of the previous subsection with a smaller labeled set, \(\rho=5\%\) (20 folds), while considering the same normal-versus-abnormal classification task. Table~\ref{tab:abn5_rank} ranks the same 264 configurations by test bAcc and follows the structure of Table~\ref{tab:abn10_rank}, without the full-supervision row.

Reducing the supervision level lowers performance and increases variability across folds.
The top-ranked configuration
is again FUSE-Predictor (MM, linear heads, \(\lambda=0\)), with \(89.0\pm3.1\%\) bAcc (\(95.2\pm2.4\%\) AUC), \(3.8\) points below the \(\rho=10\%\) setting.
The leading group is nearly tied: the ten highest-ranked configurations
span only \(0.4\) points of bAcc (\(88.6\)--\(89.0\%\)), an order of
magnitude below the fold standard deviations (\(3.1\)--\(3.8\)), so
the exact order within it carries little information. FUSE-Predictor
dominates the top ten (seven of ten rows) and as at \(\rho=10\%\), neither
\(\lambda\) nor the MLP head (rank 2) changes the result. Under the same $5\%$ of labeled patients, FUSE-Predictor (AUC $95.2\%$, balanced accuracy $89.0\%$) outperforms the supervised classifiers trained on the concatenated features: a linear head trained like our verifiers ($92.0\%$, $84.2\%$) and a logistic regression with tuned regularization ($94.1\%$, $87.0\%$) (Appendix~\ref{app:concat}).

\begin{figure*}[h!t]
  \centering
  \includegraphics[width=\textwidth]{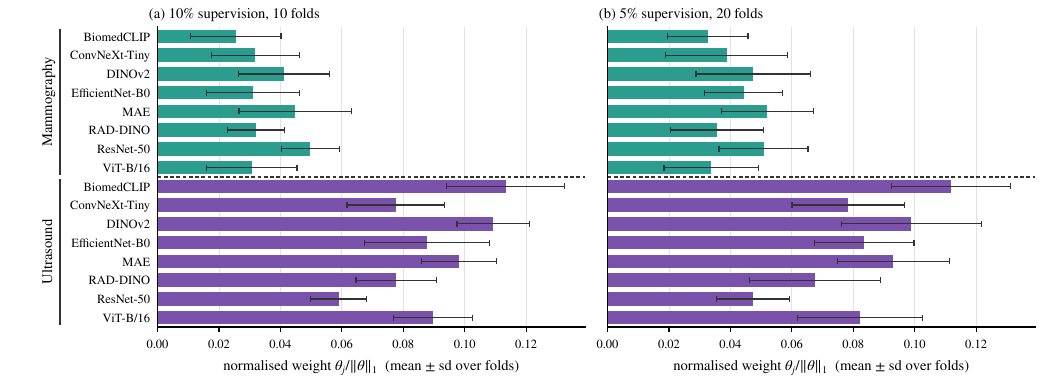}
  \caption{Learned ensemble weights for normal vs.\ abnormal classification
  by the FUSE-Predictor (MM, linear head, $\lambda=0$). Bars show the
  normalized weight $\theta_j/\|\theta\|_1$ of each verifier (mean $\pm$ s.d.
  over CV folds) with (a) 10\% supervision (10 folds) and
  (b) 5\% supervision (20 folds). MG verifiers are shown in teal,
  US verifiers in purple.}
  \label{fig:weights_abn}
\end{figure*}

The US bank is more competitive than at \(\rho=10\%\): US-only configurations occupy seven of the top ten places, the best of them
(FUSE-Predictor, \(\lambda=0.3\), rank 3) only \(0.3\) points below the best MM configuration. A logistic-regression baseline fit only on the labeled pool with the US bank (ranks 7 and 8) is within fold variability of the FUSE-Predictor variants. The best MG-only configuration (rank 188) reaches \(66.0\pm3.5\%\) bAcc and \(71.6\pm4.3\%\) AUC, significantly below methods that incorporate US information. The weights are shown in Fig.~\ref{fig:weights_abn}(b) and reveal the same modality pattern as at \(\rho=10\%\): the US verifiers receive about two thirds of the total weight (\(0.663\pm0.070\)). The best configuration is \(1.0\) point below Full-Label MLE (soft) (\(90.0\pm2.9\%\)), within fold variability.

\begin{table*}[ht]
\centering
\scriptsize
\setlength{\tabcolsep}{3pt}
\caption{Normal vs.\ abnormal at \(\rho=5\%\): configurations ranked by test bAcc (mean \(\pm\) std across the 20 folds, in \%).}
\label{tab:abn5_rank}
\begin{tabular}{clcllcccccccc}
\toprule
Rank & Method & \(\rho\) (\%) & Bank & Head & \(\lambda\) & bAcc & AUC & Acc & Recall & Precision & F1 \\
\midrule
1 & FUSE-Predictor & 5 & MM & linear & 0 & 89.0$\pm$3.1 & 95.2$\pm$2.4 & 88.9$\pm$3.1 & 88.4$\pm$4.1 & 92.3$\pm$3.3 & 90.3$\pm$2.8 \\
2 & FUSE-Predictor & 5 & MM & MLP & 0 & 88.8$\pm$3.1 & 95.2$\pm$1.9 & 88.9$\pm$3.0 & 89.2$\pm$4.3 & 91.6$\pm$3.6 & 90.3$\pm$2.7 \\
3 & FUSE-Predictor & 5 & US & linear & 0.3 & 88.7$\pm$3.5 & 94.7$\pm$2.7 & 88.8$\pm$3.5 & 89.3$\pm$5.1 & 91.4$\pm$3.5 & 90.2$\pm$3.2 \\
4 & FUSE-Predictor & 5 & MM & linear & 0.1 & 88.6$\pm$3.1 & 94.9$\pm$2.4 & 88.4$\pm$3.1 & 87.2$\pm$4.7 & 92.6$\pm$3.2 & 89.7$\pm$2.9 \\
5 & FUSE-Predictor & 5 & US & linear & 0.2 & 88.6$\pm$3.5 & 94.7$\pm$2.7 & 88.7$\pm$3.5 & 89.2$\pm$5.0 & 91.3$\pm$3.5 & 90.2$\pm$3.1 \\
6 & FUSE-Predictor & 5 & US & linear & 0.1 & 88.6$\pm$3.5 & 94.7$\pm$2.7 & 88.7$\pm$3.5 & 89.2$\pm$4.9 & 91.3$\pm$3.6 & 90.2$\pm$3.1 \\
7 & Logistic regression & 5 & US & linear & 0.5 & 88.6$\pm$3.4 & 94.5$\pm$2.6 & 88.8$\pm$3.3 & 89.7$\pm$4.6 & 91.0$\pm$3.7 & 90.3$\pm$3.0 \\
8 & Logistic regression & 5 & US & linear & 0.3 & 88.6$\pm$3.3 & 94.5$\pm$2.6 & 88.8$\pm$3.3 & 89.7$\pm$4.6 & 91.0$\pm$3.7 & 90.2$\pm$2.9 \\
9 & FUSE-Predictor & 5 & US & linear & 0.5 & 88.6$\pm$3.5 & 94.8$\pm$2.7 & 88.7$\pm$3.5 & 89.3$\pm$5.1 & 91.2$\pm$3.5 & 90.1$\pm$3.2 \\
10 & FUSE-TCI-Predictor & 5 & US & linear & 1 & 88.6$\pm$3.8 & 94.7$\pm$2.6 & 88.4$\pm$3.9 & 87.8$\pm$5.4 & 92.0$\pm$3.2 & 89.8$\pm$3.7 \\
\cmidrule(lr){1-12}{\textit{SM methods}} \\
188 & FUSE-MoM & 5 & MG & linear & 0 & 66.0$\pm$3.5 & 71.6$\pm$4.3 & 65.7$\pm$3.4 & 63.8$\pm$5.2 & 73.8$\pm$3.9 & 68.3$\pm$3.7 \\
\cmidrule(lr){1-12}
\multicolumn{12}{l}{\textit{Oracle methods}} \\
-- & Full-Label MLE (soft) & 5 & MM & linear & 0 & 90.0$\pm$2.9 & 95.5$\pm$2.1 & 90.0$\pm$3.0 & 90.3$\pm$4.4 & 92.4$\pm$2.6 & 91.3$\pm$2.7 \\
-- & Full-Label Triplet & 5 & MM & linear & 1 & 89.5$\pm$2.7 & 95.3$\pm$2.0 & 89.9$\pm$2.6 & 91.5$\pm$3.6 & 91.2$\pm$2.9 & 91.3$\pm$2.3 \\
-- & Full-Label MLE & 5 & MM & linear & 0 & 89.5$\pm$3.2 & 95.1$\pm$2.1 & 89.4$\pm$3.3 & 89.2$\pm$4.3 & 92.4$\pm$2.6 & 90.7$\pm$3.0 \\
\bottomrule
\end{tabular}
\end{table*}

\subsection{Malignant vs.\ Non-Malignant at 10\% Supervision}
\label{subsec:res_malig10}

In this task the positive class less common at 7.3\% of the patients,  so bAcc at the fixed threshold of 0.5 depends strongly on each method's operating point, whereas the AUC does not; we therefore look at both. Table~\ref{tab:malig10_rank} ranks the same 264 configurations at \(\rho=10\%\) by test bAcc, with the same structure as before.

All ten highest-ranked configurations are FUSE variants showing the benefit of this unsupervised approach. FUSE-TCI-Predictor (MM, linear heads, \(\lambda=0.5\)) ranks first, with \(84.2\pm4.3\%\) bAcc, \(92.6\pm3.5\%\) AUC and \(93.2\pm7.5\%\) recall. The ten rows span \(1.8\) points of bAcc, against fold standard deviations of \(3.5\)--\(7.7\); in particular,
its advantage over FUSE-MoM (\(83.0\%\) at \(\lambda=0\)) and over FUSE-Predictor (AUC \(92.6\%\) vs.\ \(91.0\%\) at \(\lambda=0.5\)) is within one standard deviation. Precision is low (\(21\)--\(29\%\)) and recall high (\(83\)--\(94\%\)) for all of them: at the 0.5 threshold they behave as high-recall screeners. MLP heads do not improve (best MLP configuration, rank 24: \(81.9\pm5.9\%\) bAcc, \(88.9\pm5.5\%\) AUC).
The modality pattern is reversed relative to the abnormal task. Consistent with clinical practice, as MG is particularly informative for malignancy detection, a trend also reflected in the performance of learning-based models~\cite{kvich2026multi}. The best MG-only configuration (FUSE-MoM, \(\lambda=1\), rank 7) reaches \(82.5\pm5.7\%\) bAcc, \(1.7\) points below the best MM configuration, whereas the best US-only configuration (rank 130) reaches only \(69.4\pm7.6\%\).

\begin{figure}[h!t]
  \centering
  \includegraphics[width=\columnwidth]{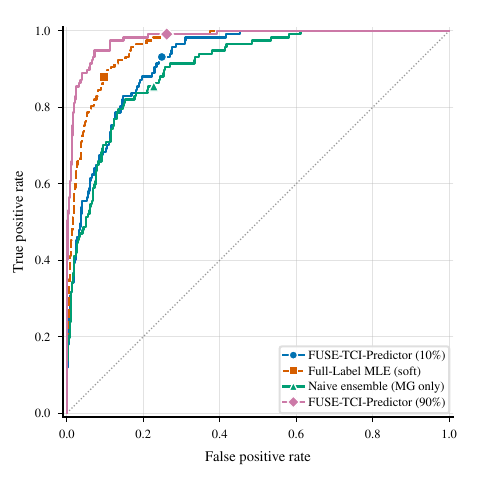}
  \caption{ROC curves for malignant vs.\ non-malignant classification. Markers show the
  operating point at threshold \(0.5\). Shown are the FUSE-TCI-Predictor with 10\%
  supervision, Full-Label MLE (soft), the Naive ensemble, and the
  FUSE-TCI-Predictor with 90\% supervision.}
  \label{fig:roc_malig}
\end{figure}

Fig.~\ref{fig:roc_malig} shows the pooled ROC curves of the best MM FUSE-TCI-Predictor, of the best-AUC MG-only configuration (Naive ensemble, \(\lambda=0\); AUC \(90.5\pm5.5\%\), bAcc \(81.3\pm5.2\%\)), of Full-Label MLE
(soft) and of the best-AUC configuration at \(\rho=90\%\) (FUSE-TCI-Predictor,
\(\lambda=1\); AUC \(98.1\pm2.3\%\), bAcc \(86.5\pm3.9\%\)). The AUC difference between the MM and MG-only curves (\(92.6\) vs.\ \(90.5\%\)) is within one standard deviation. Each patient is scored once, by the model of the fold in which they were held out.

The gap to the full-label references is larger than in the abnormal task:
\(4.9\) points of bAcc (\(89.1\pm5.3\%\)) and \(3.7\) points of AUC (\(96.3\pm2.1\%\)) below
Full-Label MLE (soft). Full-Label Triplet attains a high AUC (\(95.5\pm2.3\%\)) but
predicts no positive case at the 0.5 threshold (recall 0, bAcc \(50.0\%\)), because its
scores follow the true prevalence. At \(\rho=90\%\), the best configuration by bAcc is
FUSE-MoM (\(92.0\pm3.6\%\) bAcc, \(97.7\pm3.1\%\) AUC), \(7.8\) points above the best 10\%
configuration; by AUC it is FUSE-TCI-Predictor (\(98.1\%\) AUC but \(86.5\%\) bAcc), again
reflecting the operating-point dependence of bAcc.

We also compare with supervised classifiers trained on the concatenated frozen features of all verifiers, with the same folds and labeled subsets (Appendix~\ref{app:concat}). At $\rho=10\%$ the labeled set contains only 11--12 malignant patients. The AUC of FUSE-Predictor ($90.9\%$ for $\lambda=0$, $92.6\%$ for the best configuration) is above that of a linear head trained like our verifiers ($88.4\%$) and of a logistic regression with tuned regularization ($87.4\%$), but the differences are within the fold-to-fold variability (paired standard deviation of $4.8$--$6.7$ points). The bAcc of these baselines is not informative here, as it reflects their operating points at the 0.5 threshold: the logistic regression detects only $20\%$ of the malignant cases, whereas the linear head behaves as a high-recall screener (recall $92.4\%$, precision $16.5\%$). With $\rho=90\%$, the supervised classifiers reach an AUC of $98.2\%$ and $98.5\%$, similar to the best FUSE configuration ($98.1\%$).

\begin{figure*}[h!t]
  \centering
  \includegraphics[width=\textwidth]{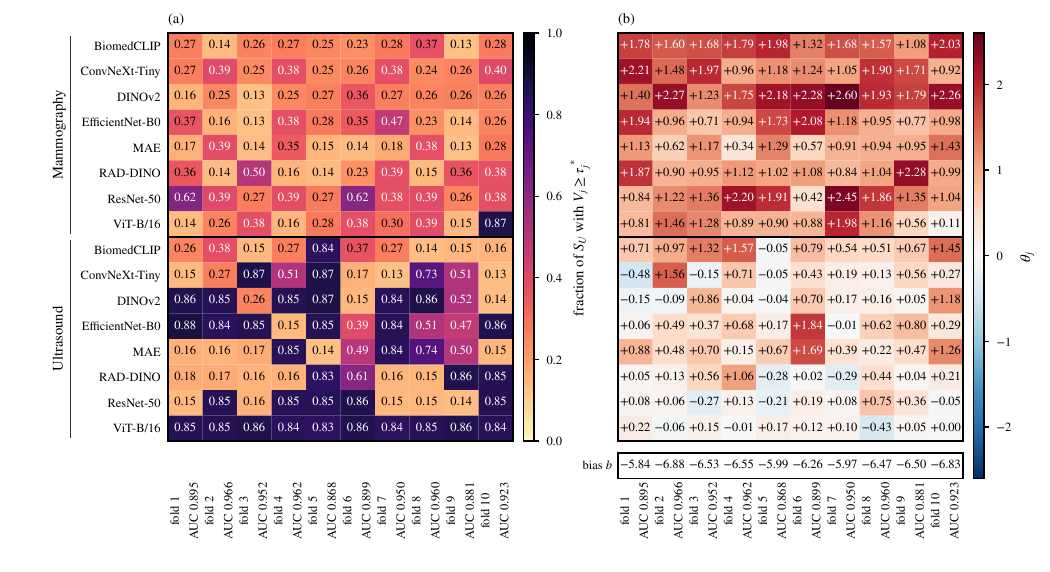}
  \caption{Per-fold diagnostics of the FUSE-TCI-Predictor (MM,
  $\lambda=0.5$, linear head) for malignant vs.\ non-malignant
  classification. (a) Fraction of unlabeled samples in \(S_U\) whose verifier output exceeds the learned threshold, \(\mathbf{V}_{\bullet j} \ge \tau_j^{*}\), shown for each verifier (rows) and fold (columns).
  (b) Learned weights $\theta_j$ and bias $b$ for each fold. Fold AUCs
  are listed under each column.}
  \label{fig:firing_weights_supp}
\end{figure*}

Note that the best-performing FUSE variant applies the thresholding function \(g_\tau\) to each verifier output. Fig.~\ref{fig:firing_weights_supp}(a) shows, for each verifier and fold, the fraction of unlabeled samples whose output lies above its learned threshold.
The learned weights are presented in Fig.~\ref{fig:firing_weights_supp}(b). In all ten folds the largest weight belongs to a MG verifier, none of the 80 MG weights is negative and 16 of the 80 US weights are.

The role of TCI is more pronounced in this task than in normal-versus-abnormal classification. TCI is incorporated in two ways: during verifier training through \(\mathcal{L}_{\mathrm{TCI}}\) in~\eqref{eq:tci_training_loss}, and, for the relevant FUSE variants, through TCI-based thresholding \(g_\tau\) during ensemble construction. All ten best-performing configurations are FUSE-based; among them, nine use at least one of these TCI mechanisms and five use both. This suggests a clear benefit from explicitly promoting verifier diversity for the more challenging malignancy-detection task, where malignant cases are clinically harder to distinguish and less frequent, providing fewer positive examples for learning.

\begin{figure*}[h!t]
  \centering
  \includegraphics[width=\textwidth]{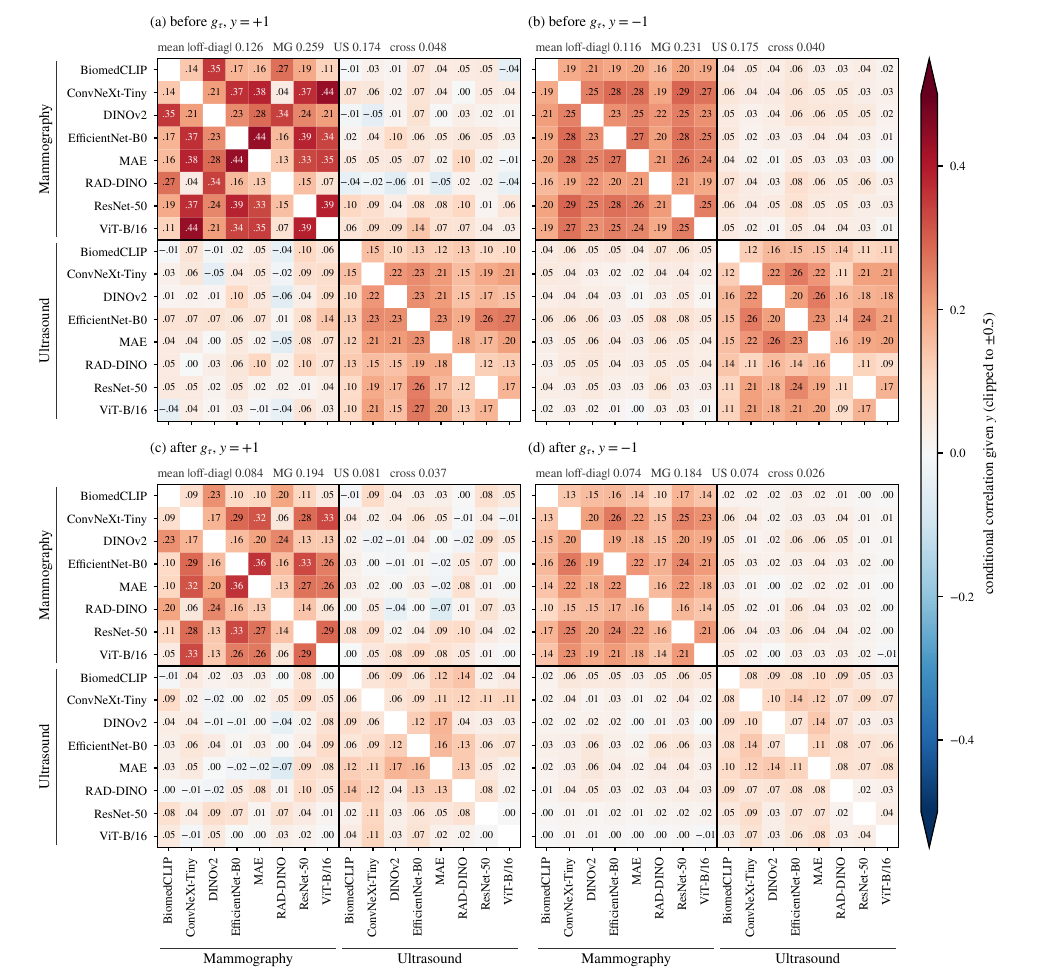}
  \caption{Conditional Pearson correlation between verifiers for the
  FUSE-TCI-Predictor (MM, $\lambda=0.5$, linear head), (a, b) before and
  (c, d) after binarisation $g_\tau$, for (a, c) $y=+1$ and (b, d) $y=-1$.
  Headers give the mean absolute off-diagonal correlation overall, within and across
  modalities.}
  \label{fig:condcorr_supp}
\end{figure*}

As a post-hoc analysis, we use conditional correlation as a weaker proxy for verifier dependence: TCI is a stronger condition than conditional uncorrelatedness, but reductions in conditional correlation still provide evidence that the binarization step increases verifier diversity. The TCI binarization step \(g_\tau\) reduces the conditional correlation between verifiers as seen in Fig.~\ref{fig:condcorr_supp}.
Conditional on \(y=+1\), the mean absolute
off-diagonal correlation drops from \(0.126\) to \(0.084\), and the within-US correlation
from \(0.174\) to \(0.081\). The selected thresholds are, however, often at the boundary of
the search grid: 
\(83\) of the \(160\) verifier--fold pairs lie at an edge (\(62\) of \(80\)
for US, \(21\) of \(80\) for MG), where the binarized verifier fires
on \(S_U\) at a rate below \(0.2\) or above \(0.8\) (Fig.~\ref{fig:firing_weights_supp}(a)). A similar pattern is observed when conditioning on \(y=-1\).

\begin{table*}[ht]
\centering
\scriptsize
\setlength{\tabcolsep}{3pt}
\caption{Malignant vs.\ non-malignant at \(\rho=10\%\): configurations ranked by test bAcc (mean \(\pm\) std across folds, in \%).}
\label{tab:malig10_rank}
\begin{tabular}{clcllcccccccc}
\toprule
Rank & Method & \(\rho\) (\%) & Bank & Head & \(\lambda\) & bAcc & AUC & Acc & Recall & Precision & F1 \\
\midrule
1 & FUSE-TCI-Predictor & 10 & MM & linear & 0.5 & 84.2$\pm$4.3 & 92.6$\pm$3.5 & 76.5$\pm$5.8 & 93.2$\pm$7.5 & 23.6$\pm$4.1 & 37.5$\pm$5.4 \\
2 & FUSE-TCI-Predictor & 10 & MM & linear & 1 & 83.4$\pm$4.4 & 92.2$\pm$3.9 & 76.6$\pm$6.0 & 91.4$\pm$9.6 & 23.6$\pm$4.5 & 37.2$\pm$5.4 \\
3 & FUSE-TCI-Predictor & 10 & MM & linear & 0 & 83.3$\pm$7.7 & 91.8$\pm$4.2 & 80.8$\pm$10.5 & 86.2$\pm$10.3 & 29.0$\pm$9.3 & 42.7$\pm$11.4 \\
4 & FUSE-MoM & 10 & MM & linear & 0 & 83.0$\pm$7.3 & 91.5$\pm$3.7 & 82.7$\pm$4.0 & 83.2$\pm$15.8 & 28.1$\pm$5.1 & 41.6$\pm$7.0 \\
5 & FUSE-TCI & 10 & MM & linear & 0.3 & 82.7$\pm$3.5 & 91.3$\pm$4.4 & 73.0$\pm$5.2 & 94.0$\pm$5.4 & 21.1$\pm$3.5 & 34.3$\pm$4.8 \\
6 & FUSE-MoM & 10 & MM & linear & 0.3 & 82.6$\pm$6.0 & 91.6$\pm$3.6 & 81.4$\pm$4.2 & 83.9$\pm$12.6 & 26.8$\pm$4.9 & 40.3$\pm$6.3 \\
7 & FUSE-MoM & 10 & MG & linear & 1 & 82.5$\pm$5.7 & 89.7$\pm$5.5 & 75.7$\pm$3.9 & 90.6$\pm$9.1 & 22.3$\pm$4.1 & 35.7$\pm$5.7 \\
8 & FUSE-TCI & 10 & MM & linear & 0.5 & 82.5$\pm$4.3 & 92.1$\pm$3.7 & 74.0$\pm$4.3 & 92.3$\pm$5.9 & 21.4$\pm$3.2 & 34.7$\pm$4.5 \\
9 & FUSE-MoM & 10 & MM & linear & 0.2 & 82.5$\pm$6.1 & 91.6$\pm$3.6 & 81.2$\pm$4.1 & 83.9$\pm$12.6 & 26.5$\pm$5.0 & 40.0$\pm$6.5 \\
10 & FUSE-TCI & 10 & MM & linear & 0.2 & 82.4$\pm$4.4 & 92.0$\pm$3.6 & 74.0$\pm$3.9 & 92.3$\pm$7.1 & 21.3$\pm$3.0 & 34.5$\pm$4.2 \\
\cmidrule(lr){1-12}{\textit{SM methods}} \\
130 & FUSE-TCI-Predictor & 10 & US & linear & 1 & 69.4$\pm$7.6 & 74.2$\pm$9.9 & 67.9$\pm$4.2 & 71.1$\pm$17.8 & 14.8$\pm$2.6 & 24.3$\pm$4.3 \\
\cmidrule(lr){1-12}
\multicolumn{12}{l}{\textit{Oracle methods}} \\
-- & Full-Label MLE (soft) & 10 & MM & linear & 0 & 89.1$\pm$5.3 & 96.3$\pm$2.1 & 90.0$\pm$3.1 & 88.1$\pm$9.6 & 42.9$\pm$8.7 & 57.3$\pm$8.9 \\
-- & Full-Label MLE (0.5) & 10 & MM & linear & 0 & 88.3$\pm$6.1 & 95.9$\pm$2.1 & 89.1$\pm$2.9 & 87.3$\pm$11.0 & 39.9$\pm$7.3 & 54.5$\pm$8.5 \\
-- & Full-Label Triplet & 10 & MM & linear & 0 & 50.0$\pm$0.0 & 95.5$\pm$2.3 & 92.7$\pm$0.2 & 0.0$\pm$0.0 & 0.0$\pm$0.0 & 0.0$\pm$0.0 \\
\midrule
\multicolumn{12}{l}{\textit{Full supervision}} \\
1 & FUSE-MoM & 90 & MM & linear & 1 & 92.0$\pm$3.6 & 97.7$\pm$3.1 & 86.5$\pm$2.7 & 98.3$\pm$5.0 & 35.5$\pm$4.9 & 52.1$\pm$5.8 \\
\bottomrule
\end{tabular}
\end{table*}

\section{Visual Interpretation of the Verifiers with Grad-CAM}
\label{sec:gradcam}

To examine which image regions drive the verifiers' decisions, we apply
Gradient-weighted Class Activation Mapping~(Grad-CAM)~\cite{selvaraju2017gradcam},
following its use for paired MG--US classification in~\cite{kvich2026multi}.
From a clinical point of view, a verifier is expected to rely on meaningful
anatomical structures, such as a mass or architectural distortion in abnormal
and malignant cases, rather than on background, text annotations or other
acquisition artifacts. Unlike~\cite{kvich2026multi}, where Grad-CAM is
applied to each SM predictor, the predictions in our
framework are made by an ensemble of the \(m=16\) verifiers of the MM bank
(Section~\ref{subsec:exp_protocol}). We therefore compute a separate map for every
verifier, and follow each map across the different roles that the patient plays in
the cross-validation.

For patient \(i\) and verifier \(j\), the map is computed for the pre-sigmoid output
of the head \(h_j\), \(\operatorname{logit}(v_{ij})\), so that warm regions are those
whose features push the verifier towards the positive class (abnormal in the
normal-vs.-abnormal task, malignant in the malignant-vs.-non-malignant task). This is
the quantity that the verifier passes to the ensemble through \(v_{ij}\), so the map
explains the verifier's actual contribution, whether its decision is correct or not.
Let \(A^k\in\mathbb{R}^{H\times W}\) be the \(k\)-th channel of the target feature map
of \(\phi_j\). The channel weights are the spatially averaged gradients,
\begin{equation}
  \gamma_k \;=\; \frac{1}{HW}\sum_{r=1}^{H}\sum_{c=1}^{W}
  \frac{\partial\, \operatorname{logit}(v_{ij})}{\partial A^k_{rc}},
  \label{eq:gradcam_alpha}
\end{equation}
and the map is their positive weighted combination,
\begin{equation}
  \mathbf{G}_{ij} \;=\; \mathrm{ReLU}\Big(\sum_k \gamma_k A^k\Big).
  \label{eq:gradcam_map}
\end{equation}
Because the extractors \(\phi_j\) are frozen and shared by all CV folds, the map of
a given patient changes between folds only through the head trained in that
fold, including the standardization of the embedding that precedes it. Differences between the
columns of Figs.~\ref{fig:gradcam_case1}--\ref{fig:gradcam_case3} therefore reflect
what each trained verifier reads from the same image features.

For the convolutional backbones of Table~\ref{tab:backbones}, the target is the last
convolutional feature map: the final residual stage of ResNet-50, the final stage of
ConvNeXt-Tiny and the head convolution of EfficientNet-B0 (a \(7\times7\) grid for a
\(224\times224\) input). All ViT backbones (ViT-B/16, MAE ViT-B/16, DINOv2 ViT-S/14,
RAD-DINO and BiomedCLIP) derive their embedding from the class token. For these
backbones, the patch tokens at the \emph{output} of the last transformer block do not
reach the embedding, so their gradient, and hence the map, is identically zero. We
instead take the patch tokens at the input of the last block's self-attention, i.e.,
the output of its first layer normalization. These tokens reach the class token
through the attention of the last block, and we reshape them into the patch grid
(\(14\times14\) for \(16\)-pixel patches at \(224\times224\)) before applying
Eqs.~\eqref{eq:gradcam_alpha}--\eqref{eq:gradcam_map}. Non-patch tokens (class and register tokens) are discarded.

\subsection{Inputs and mapping back to the image}
Each map is computed on exactly the images and preprocessing used to extract the
features on which the verifiers were trained. For US this is the single image selected
per patient; for MG these are the four images of the selected breast (CC and MLO, from
conventional MG and from synthesized C-View). As in training, the four MG embeddings are
mean-pooled before the head, so the gradient reaches all four images and a map is obtained
for each. We display the CC C-View, the synthesized 2D view also used
in~\cite{kvich2026multi}. Every backbone resizes the shorter image side and takes a
center crop, so the map covers only that crop. We invert the resize-and-crop to place
the map on the original image (bilinear upsampling) and crop all displayed maps to
that region. Each map is normalized by its own \(99\)th percentile and clipped to
\([0,1]\). Colors therefore show the \emph{relative} importance within one map and are
not comparable between maps; the verifier's evidence is given by its score \(v_{ij}\),
printed in each panel.

We use the protocol of Section~\ref{subsec:exp_protocol} with \(\rho=10\%\)
(\(K=10\), \(n_L=1\)). Over the ten folds, each patient appears once in \(S_L\),
once in the test set and eight times in \(S_U\), and is scored by ten independently
trained sets of verifiers. For every case we show three folds, one per role:
(i)~\(S_L\), the fold in which the patient is a labeled training sample;
(ii)~\(S_U\), the fold with the highest test balanced accuracy among the eight in
which the patient is unlabeled; and (iii)~Test, the fold in which the patient is
held out. The balanced accuracy shown for each fold is that of FUSE-Predictor on its
test fold. The verifier heads are retrained for each fold, and before any map is
computed we verify that the retrained heads reproduce the reported test balanced
accuracy of every fold. For each task we use the MM bank with linear heads and the
FUSE-Predictor ensemble, at the value of \(\lambda\) that gives its highest balanced
accuracy in that task: \(\lambda=0\) for normal vs.\ abnormal and \(\lambda=0.3\) for
malignant vs.\ non-malignant (Section~\ref{sec:results}). The verifiers depend on
\(\lambda\) but not on the ensemble applied to them, so the maps explain the verifiers
behind the reported results.

\subsection{Observations}
\begin{figure*}[t]
  \centering
  \includegraphics[width=0.82\textwidth]{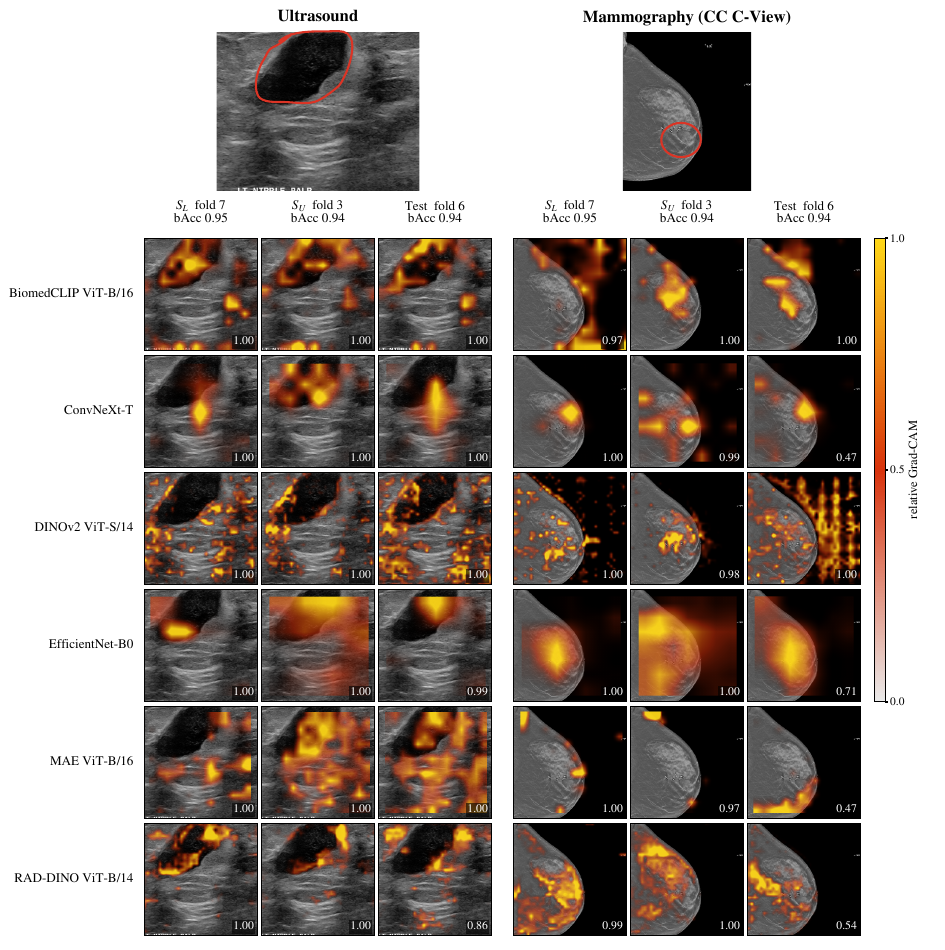}
  \caption{Grad-CAM, normal vs.\ abnormal, \(10\%\) supervision (\(\lambda=0\)): patient
  with a benign finding (label: abnormal). Left: US; right: MG (CC C-View). The original
  image is shown once per modality, with the lesion marked by the radiologist as a red
  circle; the panels show the center crop that the backbones receive. Rows: six of the
  eight backbones (one verifier each). Columns: the CV fold in which the patient is in
  \(S_L\), the best fold in which it is in \(S_U\), and the fold in which it is in
  the test set, with the fold's FUSE-Predictor test balanced accuracy. The number in
  each panel is the verifier's score \(v_{ij}\) for the abnormal class. Maps are
  normalized per panel.}
  \label{fig:gradcam_case1}
\end{figure*}

\begin{figure*}[t]
  \centering
  \includegraphics[width=0.82\textwidth]{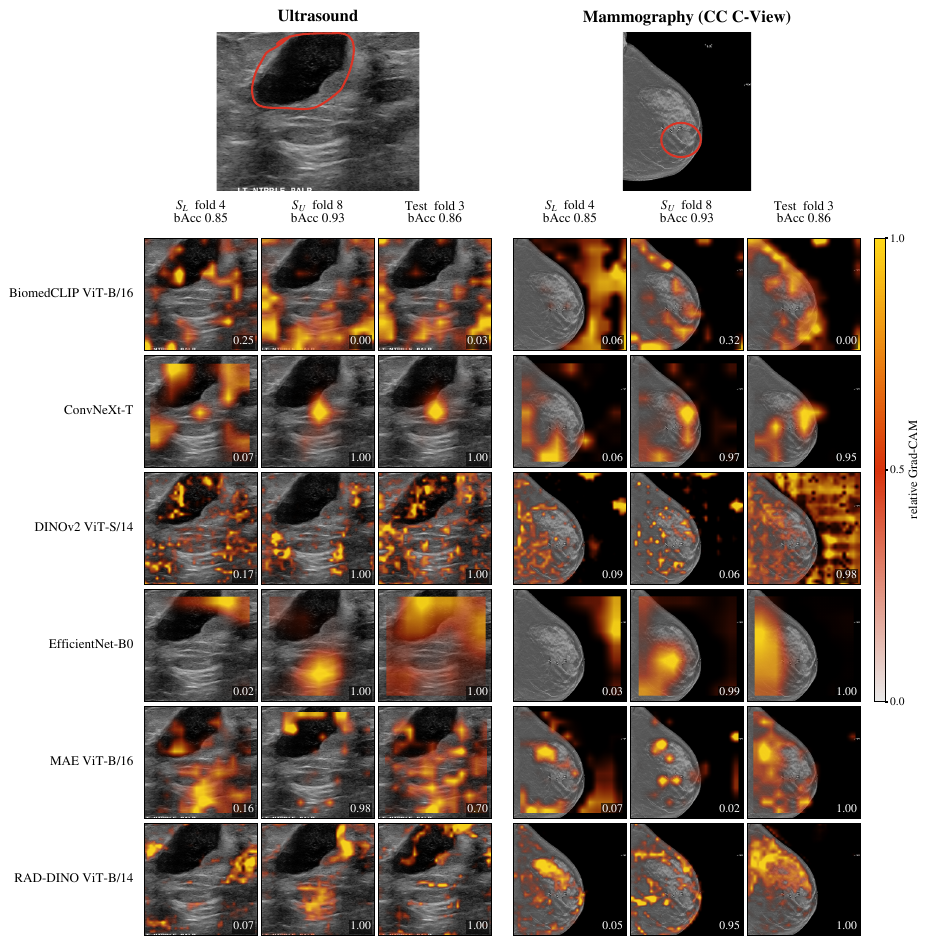}
  \caption{Grad-CAM, malignant vs.\ non-malignant, \(10\%\) supervision (\(\lambda=0.3\)):
  the patient of Fig.~\ref{fig:gradcam_case1} (benign; label: non-malignant). Layout and
  radiologist annotation (red circle) as in Fig.~\ref{fig:gradcam_case1}; scores and maps
  are for the malignant class.}
  \label{fig:gradcam_case2}
\end{figure*}

\begin{figure*}[t]
  \centering
  \includegraphics[width=0.82\textwidth]{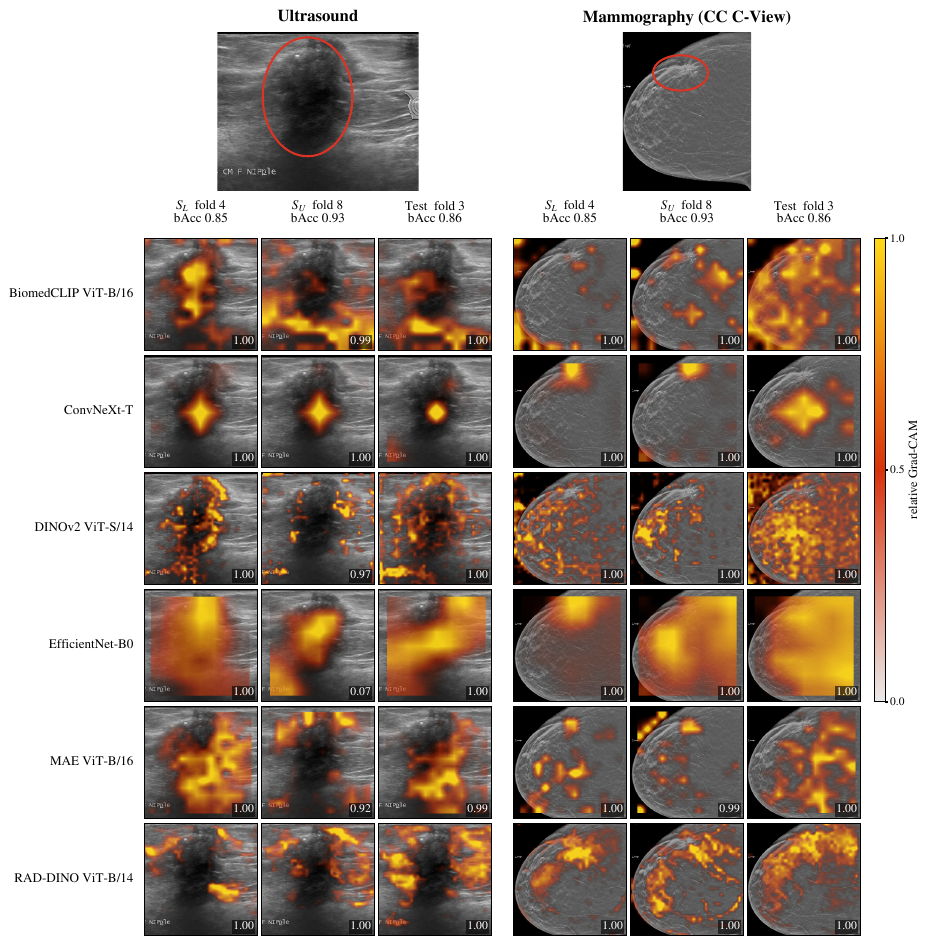}
  \caption{Grad-CAM, malignant vs.\ non-malignant, \(10\%\) supervision (\(\lambda=0.3\)):
  malignant patient. Layout and radiologist annotation (red circle) as in
  Fig.~\ref{fig:gradcam_case1}; scores and maps are for the malignant class.}
  \label{fig:gradcam_case3}
\end{figure*}

Figs.~\ref{fig:gradcam_case1}--\ref{fig:gradcam_case3} show one patient each, with US
on the left and MG on the right. The original image appears once at the top of each
modality block; the panels below it show the center crop that the backbones receive.
Each row is a backbone and each column is one of the three CV roles, with the fold
number and its balanced accuracy in the header.

The three figures show both what the verifiers attend to and how this varies across
backbones and training sets. To check whether the highlighted regions correspond to the
actual finding, a radiologist marked the lesion with a red circle on the US image and on
the CC C-View of each patient, and we compared the maps of
Figs.~\ref{fig:gradcam_case1}--\ref{fig:gradcam_case3} with these annotations.

\emph{Benign case, normal vs.\ abnormal} (Fig.~\ref{fig:gradcam_case1}). In US, the
verifiers are confident and correct in every role, and the maps agree well with the
annotated lesion. EfficientNet-B0 peaks inside it in every role, and ConvNeXt-Tiny,
BiomedCLIP and RAD-DINO place much of their response on the lesion or along its border.

In MG, the verifiers are less certain once the patient is held out: in the test fold,
ConvNeXt-Tiny and MAE score \(0.47\), RAD-DINO \(0.54\) and EfficientNet-B0 \(0.71\). The
maps tend to include the annotated region, but their strongest responses usually lie
elsewhere in the dense tissue; they cover the lesion together with its surroundings rather
than isolating it. Among the least confident MG verifiers, MAE and RAD-DINO focus most
clearly on the lesion, so they attend to the right region even when they are uncertain
whether it is abnormal. For this patient, US carries the stronger evidence of abnormality.

\emph{Benign case, malignant vs.\ non-malignant} (Fig.~\ref{fig:gradcam_case2}). The same
patient is a negative sample here. The verifiers that saw the patient labeled correctly
assign a low malignancy score. In the \(S_U\) and test folds, however, several
verifiers assign high malignancy scores; for example, ConvNeXt-Tiny in both modalities
scores the lesion \(\geq0.95\). On the same images, the maps follow the lesion noticeably
less than in the abnormality task. In US, only some maps fall on the annotated lesion, and
many respond to the surrounding tissue; in MG, the strongest responses almost never
coincide with the annotation.

\emph{Malignant case} (Fig.~\ref{fig:gradcam_case3}). The US image shows an irregular
hypoechoic mass. Almost all verifiers score it as malignant in all three roles,
including the fold in which the patient is held out. The exception is
EfficientNet-B0 in the \(S_U\) fold (\(0.07\)). In US, most verifiers attend to the
annotated mass. ConvNeXt-Tiny is the most consistent: in all three roles its response is
centered on the mass and lies almost entirely within the annotated region, and the
BiomedCLIP map in the \(S_L\) fold also covers it. EfficientNet-B0 peaks on the mass
in every role, including the \(S_U\) fold in which it scores the patient as
non-malignant. That verifier therefore locates the lesion but reads it as benign, so its
error lies in the interpretation of the lesion, not in its localization. In MG, the
radiologist marked the finding at the upper border of the breast. This is the focal
region that ConvNeXt-Tiny highlights in the \(S_L\) and \(S_U\) folds, whereas in
the test fold its map moves towards the center of the breast. RAD-DINO also
concentrates on the annotated region in all three roles, while the other ViT maps are
spread over the breast and cover the lesion only partly.

\emph{Summary.} Overall, the verifiers attend to the annotated lesion more often than not.
Localization is clearer in US, where the lesion fills a large part of the frame, than in
MG, where it is small relative to the breast and the maps also respond to other dense
tissue. The CNN verifiers, ConvNeXt-Tiny and EfficientNet-B0, locate the lesion most
reliably; their maps are compact, because of the coarse \(7\times7\) grid, and are the most
stable across folds. The ViT maps also overlap the lesion but are finer and more
dispersed; DINOv2 shows grid-like patterns in MG and sometimes responds to the background
outside the breast. Agreement with the annotation is higher in the abnormality task than
in the malignancy task. These differences between backbones also show that the verifiers
rely on partly different image evidence, which is the kind of diversity that the ensemble
is meant to exploit. These observations come from three patients, a single annotation per
image and, for MG, only the CC C-View, whereas the MG score pools four views. They
illustrate the verifiers' behavior rather than measure localization accuracy.

\section{conclusion}
\label{sec:conclusion}

This work presents a semi-supervised MM classification framework in which a small labeled subset is used to construct multiple verifiers, whose predictions are subsequently combined using semi-supervised and unsupervised ensemble methods. Fig.~\ref{fig:pipeline} summarizes our pipeline. By relying on fixed pretrained feature extractors and simple linear classification heads, the framework limits the amount of supervision required for verifier construction while allowing the ensemble to exploit the larger unlabeled set. Across both breast-classification tasks, FUSE-based methods consistently appeared among the strongest configurations, with diversity-promoting variants providing a particularly clear benefit for malignant-versus-nonmalignant classification. Despite using simple linear heads and performing MM fusion only at the verifier-ensemble stage, the proposed approach achieves performance close to fully supervised references that use substantially more labeled data together with more complex feature processing and explicit MM fusion, such as feature concatenation. The resulting ensemble weights also provide interpretability by revealing the relative contributions of individual verifiers and modalities to the final prediction.

The transparency of the ensemble formulation allows the contribution of each individual verifier to the final prediction to be examined directly and, by extension, provides insight into the relative contribution of each modality across clinical tasks. US contributed more strongly to normal-versus-abnormal classification, whereas MG became more dominant for malignancy detection, consistent with the different diagnostic roles of the two modalities.
Clinically, US is generally used as a complementary examination rather than as a stand-alone screening modality, in part because of its lower specificity compared with MG. This distinction is also closely related to the FUSE formulation, which explicitly estimates the sensitivity and specificity of the individual verifiers when constructing the ensemble, allowing differences in their diagnostic characteristics to influence the combined prediction.
Importantly, lower-weight verifiers were still useful when their predictions provided complementary information, emphasizing that ensemble performance depends not only on individual verifier accuracy but also on diversity among their predictions. The stronger role of TCI-based diversity promotion in malignancy detection further suggests that explicitly encouraging complementary verifier behavior may become increasingly important for more difficult and imbalanced classification problems.

Several limitations should be considered. First, although the proposed framework is general, the present study evaluates only one implementation using two imaging modalities, US and MG. Both modalities therefore share similar data characteristics, and the current experiments do not test the framework across fundamentally different data types. Second, the dataset was collected at a single medical center, which may limit generalization to other institutions, patient populations, acquisition protocols, and imaging systems. External validation on independent cohorts will therefore be important. Finally, as with unsupervised and semi-supervised ensemble methods more generally, the approach relies on statistical assumptions concerning verifier quality and dependence. These assumptions may not hold exactly for every task or collection of verifiers and should therefore be examined when applying the framework in new settings.

Future work should evaluate the framework on additional medical tasks, institutions, and modality combinations. In particular, the verifier formulation is not restricted to imaging and could naturally combine heterogeneous sources such as medical images, physiological time series, electronic health records, laboratory measurements, and other tabular clinical data. Applying the framework beyond imaging may, however, require different strategies for constructing a sufficiently large and diverse verifier set, since modalities such as time series or tabular data may not have the same broad collection of readily available pretrained backbone architectures as medical images. Diversity could instead be obtained through different model families, feature representations, preprocessing strategies, or modality-specific architectures. Extending the framework to such settings would provide a stronger test of its ability to combine complementary information while reducing dependence on large labeled MM datasets. More expressive verifier constructions and alternative diversity-promoting objectives could also be explored as larger labeled cohorts become available. Overall, the results demonstrate that ensembles of verifiers can provide an effective approach to MM medical classification under limited supervision, achieving performance close to fully supervised references while requiring substantially fewer labeled samples and providing interpretable insight into how different information sources are combined in the final prediction.

\appendices
\section{Additional diagnostics}
\label{app:diagnostics}

Table~\ref{tab:drop} shows the effect of dropping, as FUSE~\cite{lee2026fuse}
does, the verifiers whose estimated balanced accuracy is below $1/2$
(Section~\ref{subsec:fuse_impl}). The four FUSE variants are evaluated in four
representative settings, and the verifiers are dropped before the posterior is computed.

\begin{table}[!ht]
\centering
\footnotesize
\setlength{\tabcolsep}{14pt}
\caption{Effect of dropping verifiers with estimated balanced accuracy below $1/2$ (pooled out-of-fold bAcc / AUC, in \%, before $\rightarrow$ after).}
\label{tab:drop}
\begin{tabular}{@{}p{0.44\columnwidth}cc@{}}
\hline
Method & Before & After \\
\hline
\multicolumn{3}{l}{\emph{Abnormal, MM, $\rho=10\%$, $\lambda=0$}} \\
FUSE-MoM & 91.5 / 96.6 & unchanged \\
FUSE-Predictor & 92.8 / 97.0 & unchanged \\
\hline
\multicolumn{3}{l}{\emph{Abnormal, MM, $\rho=5\%$, $\lambda=0$}} \\
FUSE-MoM & 88.1 / 94.6 & unchanged \\
FUSE-Predictor & 89.0 / 95.1 & unchanged \\
\hline
\multicolumn{3}{l}{\emph{Malignant, MM, $\lambda=0$}} \\
FUSE-MoM & 82.8 / 91.0 & 82.0 / 91.5 \\
FUSE-Predictor & 80.7 / 90.4 & 81.6 / 90.7 \\
\hline
\multicolumn{3}{l}{\emph{Malignant, MM, $\lambda=0.5$}} \\
FUSE-MoM & 82.1 / 91.3 & unchanged \\
FUSE-TCI & 82.8 / 91.9 & 82.8 / 91.8 \\
FUSE-TCI-Predictor & 84.0 / 92.2 & unchanged \\
\hline
\end{tabular}
\end{table}

\section{Supervised feature-concatenation baselines}\label{app:concat}
To isolate the benefit of the ensemble, we trained two supervised classifiers on the concatenated frozen features of all verifiers (14{,}592 dimensions for MM), with the same folds, labeled subsets $S_L$ and standardization as FUSE; $S_U$ and the TCI term are not used, and the test fold is used only for scoring. \emph{Concat-Linear} is a single linear head with two outputs, trained with the recipe of the verifier heads (Section~\ref{subsec:exp_protocol}). \emph{Concat-LR} is an $\ell_2$-regularized logistic regression with class-balanced weights, whose regularization strength $C\in\{10^{-5},\dots,1\}$ is selected by inner cross-validation on $S_L$. Both use a threshold of 0.5, and AUC is computed from the pre-sigmoid scores, since 9--16\% of the Concat-Linear probabilities on MM are exactly 0 or 1. Table~\ref{tab:concat} compares them with FUSE-Predictor (linear heads, $\lambda=0$).

Table~\ref{tab:concat} shows that, for abnormal-vs-normal at $\rho=5\%$ and $10\%$, the advantage of FUSE-Predictor in balanced accuracy is consistent across folds (it is above Concat-Linear in 19 of 20 and 10 of 10 folds, and above Concat-LR in 16 of 20 and 8 of 10 folds, respectively), and that it disappears at $\rho=90\%$. For malignant-vs-rest, the differences are of the order of the fold-to-fold variability, as the labeled set at $\rho=10\%$ contains only 11--12 malignant patients; the threshold-dependent metrics of Concat-LR are not informative for this task, as it detects only 20\% of the malignant cases at the 0.5 threshold.

\begin{table*}[t]
\centering\small\setlength{\tabcolsep}{4pt}
\caption{Comparison with supervised classifiers on concatenated features (MM). Mean $\pm$ SD over folds (\%). For $\rho=5\%$ ($K=20$) each patient is tested twice, so SDs are not comparable with $\rho=10\%$ and $90\%$. ``Best config.'' is the top-ranked FUSE variant in Tables~III--V, selected on the test folds.}
\label{tab:concat}
\begin{tabular}{llcccccc}
\toprule
Task, $\rho$ & Method & bAcc & AUC & Acc & Recall & Precision & F1 \\
\midrule
Abnormal, 5\% & Concat-Linear & 84.2$\pm$3.5 & 92.0$\pm$3.0 & 83.5$\pm$3.5 & 80.1$\pm$5.5 & 90.8$\pm$4.6 & 84.9$\pm$3.4 \\
 & Concat-LR & 87.0$\pm$3.6 & 94.1$\pm$2.3 & 87.3$\pm$3.6 & 88.6$\pm$5.5 & 89.7$\pm$4.0 & 89.0$\pm$3.3 \\
 & FUSE-Predictor & 89.0$\pm$3.1 & 95.2$\pm$2.4 & 88.9$\pm$3.1 & 88.4$\pm$4.1 & 92.3$\pm$3.3 & 90.3$\pm$2.8 \\
\midrule
Abnormal, 10\% & Concat-Linear & 88.4$\pm$2.4 & 95.0$\pm$1.8 & 88.0$\pm$2.6 & 85.5$\pm$4.9 & 93.3$\pm$2.8 & 89.1$\pm$2.6 \\
 & Concat-LR & 91.5$\pm$1.5 & 96.7$\pm$1.1 & 91.7$\pm$1.6 & 92.8$\pm$3.3 & 93.0$\pm$2.0 & 92.9$\pm$1.5 \\
 & FUSE-Predictor & 92.8$\pm$1.0 & 97.1$\pm$0.9 & 92.8$\pm$0.9 & 92.9$\pm$2.6 & 94.8$\pm$2.3 & 93.8$\pm$0.8 \\
\midrule
Abnormal, 90\% & Concat-Linear & 94.1$\pm$1.7 & 98.1$\pm$1.0 & 94.0$\pm$1.9 & 93.5$\pm$3.1 & 96.0$\pm$0.7 & 94.7$\pm$1.7 \\
 & Concat-LR & 94.9$\pm$1.3 & 98.6$\pm$0.7 & 95.0$\pm$1.4 & 95.7$\pm$2.2 & 95.8$\pm$1.2 & 95.7$\pm$1.3 \\
 & FUSE-Predictor & 92.9$\pm$1.5 & 98.1$\pm$0.8 & 93.3$\pm$1.5 & 95.5$\pm$2.6 & 93.3$\pm$1.6 & 94.3$\pm$1.4 \\
 & Best config. & 94.5$\pm$1.0 & 98.3$\pm$0.9 & 94.6$\pm$1.1 & 94.9$\pm$2.8 & 95.8$\pm$1.4 & 95.3$\pm$1.1 \\
\midrule
Malignant, 10\% & Concat-Linear & 77.4$\pm$6.0 & 88.4$\pm$6.8 & 64.6$\pm$4.7 & 92.4$\pm$9.5 & 16.5$\pm$2.8 & 28.0$\pm$4.3 \\
 & Concat-LR & 59.3$\pm$6.1 & 87.4$\pm$7.6 & 92.5$\pm$2.5 & 20.4$\pm$13.4 & 63.5$\pm$38.5 & 27.1$\pm$15.1 \\
 & FUSE-Predictor & 80.8$\pm$7.0 & 90.9$\pm$3.5 & 84.7$\pm$4.5 & 76.2$\pm$14.4 & 30.8$\pm$7.4 & 42.9$\pm$8.3 \\
 & Best config. & 84.2$\pm$4.3 & 92.6$\pm$3.5 & 76.5$\pm$5.8 & 93.2$\pm$7.5 & 23.6$\pm$4.1 & 37.5$\pm$5.4 \\
\midrule
Malignant, 90\% & Concat-Linear & 83.5$\pm$2.7 & 98.2$\pm$2.3 & 70.9$\pm$3.6 & 98.3$\pm$3.3 & 20.2$\pm$2.9 & 33.4$\pm$3.9 \\
 & Concat-LR & 84.9$\pm$6.5 & 98.5$\pm$1.7 & 97.4$\pm$1.3 & 70.2$\pm$12.8 & 91.7$\pm$7.9 & 79.2$\pm$10.8 \\
 & FUSE-Predictor & 77.7$\pm$8.1 & 96.0$\pm$4.8 & 95.7$\pm$1.6 & 56.7$\pm$15.9 & 78.9$\pm$15.6 & 65.0$\pm$14.3 \\
 & Best config. & 92.0$\pm$3.6 & 97.7$\pm$3.1 & 86.5$\pm$2.7 & 98.3$\pm$5.0 & 35.5$\pm$4.9 & 52.1$\pm$5.8 \\
\bottomrule
\end{tabular}
\end{table*}

\bibliographystyle{IEEEtran}
\bibliography{references}

\end{document}